\documentclass[pre,showpacs,preprintnumbers,amsmath,amssymb]{revtex4-1}
\usepackage{graphicx}
\usepackage{bm}

\usepackage{booktabs}
\usepackage{multirow}
\usepackage{float}
\usepackage{color}
\usepackage{amsmath}
\usepackage{ragged2e}
\usepackage{graphicx}
\usepackage{xcolor}
\usepackage{hhline}
\usepackage{physics}
\usepackage{amssymb}
\usepackage{epsfig}
\usepackage[colorlinks=true, allcolors=blue]{hyperref}
\DeclareGraphicsExtensions{.png,.pdf}

\begin{document}

\title{Multivariate Wishart processes: a computational search for universality classes
}
\author{Ratul Dutta and Pragya Shukla}
\affiliation{ Department of Physics, Indian Institute of Technology, Kharagpur-721302, West Bengal, India \\\\
E-Mail: shukla@phy.iitkgp.ac.in}
\date{\today}

\widetext

\begin{abstract}

We numerically investigate the spectral statistics of the multivariate Wishart processes, seeking presence of universality classes in parametric regimes away from the stationary limit i.e standard Wishart ensembles. 
Our search is motivated by a recent theory \cite{wis-multi} that predicts a classification of generalized Wishart ensembles by a continuum range of  universality classes based on a single parameter, referred as the complexity parameter. Our findings, based on four prototypical spectral measures, namely, spectral density, distance measure,  extreme eigenvalue distribution as well as principal component analysis, reveal  hidden universalities across many  ensembles and thereby verify the important role played by the complexity parameter: it acts as a collective complexity coordinate governing the evolution of multiple spectral observables. The latter insight is useful not only for fundamental knowledge but also for many industrial application based on high-dimensional measurements and data analysis.


\end{abstract}

\maketitle

\section{Introduction}

 A  Wishart matrix is basically a tool to extract underlying significant correlations in high dimensions, separating real from the accidental i.e genuine signals from the noise, and is an important approach to gain insights into how complex systems learn, store, and process information. Indeed linear operators  in many domains  can be represented by Wishart matrices e.g. reduced density matrices in quantum information \cite{page, zyc01, psds1, satya1}, feature covariance matrix  in deep neural networks \cite{penn1, karoui, penn17a, penn17b, penn17c}, gram matrices in kernel analysis \cite{jac18, fan20, sag17, adv20},  sample correlations matrices in high-dimensional statistical data analysis where classical statistics fails \cite{karoui}, signal processing in wireless communications \cite{tel99, tul04, dig04}, and asset returns in finance and atmospheric physics \cite{lal99, ple99, bou11, fyw, fyw1} etc.

 The complexity of a system, in general, makes it difficult to determine some or almost all matrix elements of a relevant linear operator in a physically motivated basis. This leaves the operator best described by a matrix  ensemble where system information is incorporated through ensemble parameters.   Varied nature of complexity from one system to another often manifest through the nature of ensemble and its multiple parameters. Indeed,  for the operators describing correlations among high dimensional data, the generic ensemble is often a generalized Wishart ensemble i.e a multivariate Gaussian ensemble of positive semi-definite random matrices. The dynamical aspects of the systems where these matrices appear can be taken into account by variation of ensemble parameters over time that lead to generalized Gaussian processes i.e a multivariate version of standard Gaussian processes. The latter describe a stochastic dynamics (diffusion with drift) in the space of positive semi-definite matrices induced by a perturbation of a stationary Wishart ensemble  of one universality class by another, with perturbation strength as the evolution parameter \cite{sp, pslg}.

A standard Wishart ensemble is the simplest version of generalized Wishart ensemble, constructed from identical and independently distributed  Gaussian vectors and thereby essentially free of any parameters. While the latter aspect leaves their  statistical behavior invariant and technically easier to analyze,  such ensembles can not appropriately describe generic dynamical processes that occur due to variation of multiple system conditions over time.   Indeed a generalization that takes into account all system conditions  introduces multiple parametric dependence in the ensemble, leaving it no longer invariant under basis transformation (in contrast to standard Wishart case) which makes their theoretical analysis a non-trivial task \cite{pijmp}. As a consequence, a detailed information about generalized Wishart processes still remains missing notwithstanding their appearance  in many domains. Fortunately considerable progress in this context was made in a recent study  \cite{wis-multi} that pursued and developed an important  formulation for  multivariate Wishart process, previously known in context of unconstrained Hermitian and non-Hermitian process only \cite{pijmp, psds1, psgs1, psrd1}. This can briefly be described as follows:  while an ensemble representing  a physical system may in general depend on a large number of independent ensemble parameters, its spectral statistics exhibits a remarkable dimensional reduction: all dependence on these parameters enters collectively through a single effective parameter. The latter, referred as the \textit{complexity parameter}, encapsulates the collective influence of the of randomness, correlations, and interactions that are already in the data.  A multiparametric dynamical process in the ensemble parameter space  can thus be mapped to  a single parameter process, confined to a specific path in complexity space (consisting of complexity constants as well as the complexity parameter) \cite{wis-multi, pijmp, psds1, psgs1, psrd1}, both leading to same stochastic process in the matrix space.  The complexity constants that determine the path  depend on the basis representation that preserves the exact symmetries and conservation laws of the physical system (i.e those remaining invariant when system conditions change).

 The ramifications of the complexity parameter formulation are manifold and wide ranging. The formulation  predicts existence of hidden connections/ universality of the spectral statistics among a wide range of complex systems: with all dependence on system parameters entering through a single collective complexity parameter, physically distinct systems, subject to analogous exact symmetry conditions and conservation laws,  evolve along a common path  in complexity space as the system conditions vary and belong to the same spectral universality class if they occur at the same location on the path. To elaborate in present context,  the covariance matrices constructed from the data matrices with the same values of rescaled complexity parameter (rescaling by their local mean level spectral densities) are predicted to exhibit statistically similar spectral properties even if their underlying structures are very different (applicable for matrices with same symmetry class).  Thus, despite the high dimensionality and structural complexity typically associated with covariance matrices, their spectral statistics is predicted to be largely independent of the microscopic details once formulated in terms of the complexity parameter. In particular, variations in entry distributions, fine-scale correlations, or system-specific structural features are predicted  not to significantly alter the global spectral characteristics. The complexity parameter therefore provides an effective coordinate for characterizing, comparing, and controlling complex systems on the basis of their spectral statistics. This makes it an important tool for many realistic applications too e.g. in data and information sciences, neural networks,  communication networks, manufacturing etc. Indeed  the basic idea of many system parameters $\to \Lambda \to $ spectral signature makes $\Lambda$ a potential system-level diagnostic variable e.g.  in fault detection. The parameter $\Lambda$ can potentially be used as an experimentally measurable "complexity coordinate" as well as in an experimentally reverse situation e.g. given a spectrum of an unknown system, knowledge of its universality class determines $\Lambda$ characterizing it. The latter can subsequently be used to extract information about the underlying system from a  specific spectrum. The reduction to a single governing parameter  provides a powerful technical simplification too: using the common mathematical formulation,  the mathematical results already known for a given generalized Wishart process by  some system specific technique can then directly be extended to another. 
The formulation also suggests a  complexity-based phase diagram i.e replacing conventional multidimensional phase diagrams by a one-dimensional complexity diagram.

The potentially far-reaching implications of the theoretical predictions in \cite{wis-multi} make it imperative to verify them by a numerical analysis of the spectral statistics of different Wishart ensembles.   As discussed in \cite{wis-multi}, the local spectral statistics is governed by the rescaled complexity parameter, with rescaling dependent on the local mean level spacing. Thus  two  ensemble with different ensemble parameters sets, say ${\mathcal S_1}$ and ${\mathcal S_2}$ but with same matrix constraints (e.g. real symmetric or complex Hermitian) are predicted to have analogous local spectral statistics  if they share same spectral complexity parameter. The analogy is therefore at best local and is predicted to  breakdown if any  change in either/or sets ${\mathcal S_1}$ or ${\mathcal S_2}$ occurs. The common mathematical formulation \cite{wis-multi} however also predicts that two different multivariate Wishart ensembles follow the same path of evolution with stationary Wishart ensembles as the end point  if both are subjected to analogous exact symmetry conditions. The numerical analysis required for the verification  is therefore multi-component and  computationally exhaustive: this not only requires numerical comparison of a specific spectral measure for different ensembles at  fixed sets of their parameters, a detailed investigation is also required  to verify the analogy of the path of evolution as the ensemble parameters vary. Additionally, to ensure that the analogy is extended to all spectral measures, the investigation  is required for many of them.  In addition, as the solution of differential equations is obtained for large matrix sizes, we need to consider many large size ensembles, each consisting of large size matrices.

To optimize the insights notwithstanding computational time limitations, the analysis requires a careful choice of the ensembles, involving generic sets of ensemble parameters leading to varied form of matrix elements combinations. 
For this purpose, here we investigate  multivariate Wishart ensembles of two different types, namely, those consisting of effectively sparse ensembles due to decaying variances  and physically sparse ensembles consisting of matrices with many exactly zero elements. We emphasize here that a typical matrix in an "effectively sparse" ensemble may or may not have exactly zero elements and that can also vary across the ensemble. In contrast, a physically sparse ensemble considered in present study refers to all matrices in the ensemble with same number of exact zeros, the latter remaining unaffected by a variation of ensemble parameters. Based on an extensive numerical analysis, for many parametric combinations of four different ensembles, of the parametric evolution of many  spectral measures, namely, ensemble averaged spectral density, its cumulative behavior for a fixed spectral point, extreme eigenvalue statistics and principal component analysis through scree plots, we find strong evidence of the validity of the complexity parameter formulation among considered ensembles. This is also consistent with the intuition based on previous studies on complex systems, indicating that their statistical behavior  is not sensitive to specific system parametric details and is governed by very few parameters.

The paper is organized as follows. The complexity parameter formulation of the spectral statistics is derived in detail in \cite{wis-multi};  we  review it here to keep the paper self contained but only briefly to avoid repetition. This is followed by the description of the ensemble densities of the ensembles used for our numerical analysis. The theoretical formulation for the ensemble averaged spectral density $\langle \rho_e(e) \rangle$  for a given set of system parameters is also discussed in  \cite{wis-multi}. Here we  compare the numerical results for $\langle \rho_e(e) \rangle$ for each ensemble for many free parameter values with theoretical prediction. The measure $\langle \rho_e(e) \rangle$ is however a one point measure in $\tau$: it   describes the statistical behavior with respect to $e$ for a fixed set of ensemble parameters. As the theory in \cite{wis-multi} predicts a single parameter evolution of  $\langle \rho_e(e) \rangle$ notwithstanding multiple parameter dependence of the ensemble density, it is also imperative to analyze the $\langle \rho_e(e) \rangle$-behavior for a fixed $e$ but varying ensemble parameters too. We pursue it here  by analyzing a spectral distance measure, defined in terms of the cumulative spectral density, for many combinations  of the ensemble parameters. To understand the relevance of the complexity parameter for edge behavior, we  subsequently analyze the statistics of extreme eigenvalues, a measure with extensive interest and relevance across the domains.  In data-analysis, the eigenvectors corresponding to a few  large eigenvalues often   capture most of the system’s total variance and therefore reflect its dominant behavior. Smaller eigenvalues occur as noise, and random fluctuations that exclude them help reduce unnecessary clutter in the results. This renders identification of the dominant eigenvectors, referred as the principal component analysis (PCA), an important tool for the dimensionality reduction of the data.
The  wide ranging applications of PCA  motivates us to pursue it here and seek the hidden universality if any underlying different data structures. As a complexity parameter formulation of PCA is not available so far \cite{wis-multi}, the results obtained here can potentially be useful for theoretical formulation  in this context.

 \section{Multiparametric Wishart process} 
 
 A Wishart matrix  is a semi-positive square random Hermitian matrix, with its entries measuring the covariance between each pair of elements of a given random vector or many pairs of vectors with real or complex entries; for clarity here we confine the discussion only to cases with real entries.  
 
 Consider a real rectangular matrix, say $C$, of dimension $(N+\nu) \times N$, with its singular value decomposition   given as $C= U^T {\Lambda} V$ with $\Lambda$ as a $(N+\nu) \times N$ rectangular diagonal matrix. The  latter consists of  $N$ singular values of $C$, referred here as $\lambda_j$, appearing along the diagonals of upper $N \times N$ block, supplemented by lower block consisting of $\nu$ rows with entries as zero. Here $U$ and $V$ are the orthogonal matrices, of size  $(N+\nu) \times (N+\nu)$ and $N \times N$, respectively : $U \cdot U^T =I$ and $V^T \cdot V =I$ with $I$ as an identity matrix.

The matrix $C$ is associated with two types of sample covariance matrices,  namely,  a  $N \times N $ matrix  $S= C^T \cdot. C$ and $(N+\nu)  \times (N+\nu) $  matrix $W=C \cdot C^T$.  Using the singular value decomposition of $C$, the  eigenvalue equation for $S$ can be given as as $E_s = V^T S  V$ with  $E_s=\left[e_n \delta_{mn} \right]$ as the $N \times N$ eigenvalue matrix. Similarly the  eigenvalue equation for $W$ can be given as as $E_w = U^T W  U$ with  $E_w=\left[e_n \delta_{mn} \right]$ as the $(N+\nu) \times (N+\nu)$ eigenvalue matrix, with $N$ of its eigenvalues same as that of $S$ and rest $\nu$ eigenvalues exactly zero. For clarity, the latter are chosen as  the last $\nu$ eigenvalues i.e $e_{N+k}=0$ for $k=1 \to \nu$.  Both $E_s$ and $E_w$ are related to the singular values of  $C$.

With our interest in the spectral statistics of generalized Wishart ensemble of $W$-matrices,  we consider an ensemble of  rectangular matrices $C$ with independent, Gaussian distributed elements with arbitrary mean values  and variances,
 \begin{eqnarray}
{\rho}(C; v,b) = \mathcal{N} \;  {\rm exp}\left[-  \sum_{k,l} \;{1\over 2 v_{kl}} \left( C_{kl} -b_{kl} \right)^2 \right] 
\label{rhoz}
\end{eqnarray}
with $\sum_{k,l}  \equiv \sum_{k=1}^{(N+\nu)} \sum_{l=1}^{N} $ and the normalization constant $\mathcal{N} = \prod_{k,l} (2 \pi v_{kl})^{-1/2} $.  Here $v \equiv \left[v_{kl} \right]$ and $b\equiv \left[b_{kl} \right]$ refer to the matrices of variances and mean values of $C_{kl}$:
$\langle{C_{kl}}\rangle = b_{kl}$ and  $\langle{C_{kl}^2 }\rangle - \langle{C_{kl}}\rangle^2  = v_{kl}$. Clearly, with different choices of $v$ and $b$-matrices with some of them  approaching  zero values too, eq.(\ref{rhoz}) can give rise to varied ensembles of  the matrices $C$; later we use  different choices of $v$ and $b$-matrices for a numerical verification of our results.

 \subsection{Complexity parameter formulation of the spectral statistics}

As $W$ is represented by an ensemble, its non-zero eigenvalues $e_n $, $n=1 \to N$, can at best be described by a joint probability density function ({\it jpdf}) $P_e \equiv P_e(e_1,  \ldots e_N)$.  Based on complexity parameter formulation discussed in detail in \cite{wis-multi}, the multi-parametric evolution of $P_e$ in $\{v_{kl}, b_{kl}\}$ parameter space, from an arbitrary initial state, can be mapped to  a single parameter evolution $\tau$ in complexity parameter space,

\begin{eqnarray}
\frac{\partial P_{e}}{\partial \tau}= \sum_{n=1}^N \left[\frac{\partial^2 (e_n \; P_{e})}{\partial e_n^2} - \frac{\partial}{\partial e_n}\left( \sum_{m=1}^N \frac{ e_n}{e_n- e_m} + \alpha - 2 \gamma e_n  \right)  P_{e}\right]
\label{pdl1}
\end{eqnarray}
with $\alpha ={\nu+1\over 2}$ and 
\begin{eqnarray}
\tau=-\frac{1}{2 \gamma}
\left[\sum_{(k,l} q_{kl;1} \ln|1-2\gamma v_{kl}|+2\sum_{(k,l)} q_{kl;2} \ln|b_{kl}|
\right]+c_1
\label{y}
\end{eqnarray}
with  $q_{kl;1}, q_{kl;2}$ as arbitrary constants and their values depend on the characteristic surface in $\{v,b \}$ space over which the evolution takes place.  Here $\gamma$ is an arbitrary parameter, marking the final state of the ensemble  (giving the variance of  matrix elements at the end of the evolution) and  the arbitrary constant $c_1$ in eq.(\ref{y}) is determined by the initial state of the ensemble. Assuming that the latter is  characterized by the parameters $v_{kl;0}, b_{kl;0}$, and, denoting corresponding $\tau$  as $\tau_0$, we then have 
\begin{equation}
 \tau_1 \equiv \tau-\tau_0 = \frac{1}{2 \gamma}
\left[\sum_{k,l} q_{kl;1} \ln \frac{|1-2\gamma v_{kl;0}|}{|1-2\gamma v_{kl}|} +2 \sum_{k,l} q_{kl;2} \ln \frac{|b_{kl;0}|}{|b_{kl}|}
\right]
\label{t1}
\end{equation}
As clear from the above, $\tau_1 \equiv\tau-\tau_0$ involves only evolving $v_{kl}, b_{kl}$, those remaining constant through out the evolution are canceled by the $\tau_0$. Further, for  $v_{kl} \to 1/2 \gamma$ or $b_{kl} \to 0$, during the evolution, the above equation has a logarithmic singularity but the latter can be avoided by choosing the correct characteristic solution (e.g by setting $q_{kl;1}=0$ or $q_{kl:2}=0$ respectively).   As discussed in \cite{wis-multi}, $\tau$ in eq.(\ref{y}) is obtained by solving a set of first order differential equations and can in general be of more complicated form. As it contains information about the complexity of the ensemble,   $\tau$ is referred as the ensemble complexity parameter.

For $ (\tau-\tau_0) \to \infty$, the diffusive dynamics described by eq.(\ref{pdl1}) approaches the stationary limit i.e the spectral {\it jpdf} of the standard Wishart ensemble. Further eq.(\ref{pdl1})   is obtained by assuming  $P_{e}$  subjected to following boundary condition: $P_{e} \to 0$ for $e_n \to [0, \infty )$ for $n=1 \to N$; this follows because the higher order moments of the ensemble density are assumed to be negligible. Hereafter,  we use the short notation $f(e)$  for $f(e_1, \ldots, e_N)$ for any arbitrary function $f$ unless full notation required for clarity.

\subsection{Spectral measures}

All spectral statistical measures can in principle be derived from the {\it jpdf}  $P_e$ of the eigenvalues. This, along with eq.(\ref{pdl1}), then implies a complexity parameter formulation of the measures; some of these measures  were derived in  \cite{wis-multi}. With an objective to verify them numerically, here we briefly review their formulation in terms of the complexity parameter.

\vspace{0.1in} 

{\it Ensemble averaged spectral density:} The spectral density $\rho_e(e)$ at a  point $e$ on the real spectral line is defined as $\rho_e(e)  = \sum_{k=1}^N \delta(e-e_k)$. An ensemble average of $\rho_e(e, \tau)$  at  $e$   can then be expressed as    $\langle \rho_e(e, \tau)\rangle   = {R_1\over N} $ with $R_1(e, \tau) =\sum_{n=1}^N \int \delta(e-e_n) \; P_e(e, \tau) \; {\rm D} \Omega$; here  $\langle . \rangle$ implies the ensemble averaging. Using eq.(\ref{pdl1}), the $\tau$-governed evolution of $R_{1}(e, \tau)$ from an arbitrary initial condition, say $R_{1}(e, 0)$, can be described as \cite{wis-multi}

\begin{eqnarray}
\frac{\partial R_{1}}{\partial \tau} = \frac{\partial}{\partial e}  \bigg[(2 \gamma e  -c_0) R_{1}
     -   {\bf P}\int \frac{{e \; R}_{2} }{e-e'} \, de' \bigg] 
\label{rr2}     
\end{eqnarray}     
with $c_0= \frac{\nu+1}{2 N}$ and  symbol ${\bf P}$ implying the principal part of the integral and ${R}_{2} \equiv {R}_{2}(e,e')$ as the two point correlation of the eigenvalue $e$ with another real eigenvalues $e'$. The above equation was solved in \cite{wis-multi} for many initial conditions. 

\vspace{0.1in} 

{\it Largest eigenvalue density:} Another  important measure relevant in many domains where Wishart matrices appear is the distribution of the largest or smallest eigenvalue over the ensemble. Denoting the largest eigenvalue as $y$, the probability density $P_{\rm lg} (y)$   is defined in terms of $P_x$ as $P_{\rm lg} (y) =  \sum_{n=1}^N \int_{0}^{y} {\prod \atop {k=1, \not=n}} {\rm d}x_n  \int_{0}^{\infty} {\rm d}x_n \; \delta(y -x_n) \, P_x $. Using eq.(\ref{pdl1}), a general solution for $P_{\rm lg}(y, \tau)$ is given as \cite{wis-multi},
  \begin{eqnarray}
P_{\rm lg}(y, \tau |\tau_0)  =  y^{\mu+1} \; {\rm e}^{-2 \gamma y - (y)^{-1} } \;  \sum_{n=0}^{\infty}   C_n \; {\rm e}^{ -2 n \gamma (\tau-\tau_0)  } \,  {\rm He}_n \left[{2 \gamma \over \sqrt{\mu}} \left(y - y_c\right)  \right] 
\label{px8}
\end{eqnarray}
where $\mu \approx (1/2) (\nu-7) +N$,
${\rm He}_n(z)$ as $n^{th}$ order probabilities' Hermite polynomials, subject to orthogonality relation $\int_{-\infty}^{\infty} e^{-z^2/2} {\rm He}_n(z) {\rm He}_m(z)\,dz =\sqrt{2\pi}\,n!\delta_{nm}$.  The coefficients $C_n$ in eq.(\ref{px8}) can be determined 
by using the orthogonality condition along with the initial condition $P_{\rm lg}(y , \tau_0)$ at $\tau=\tau_0$: 
$C_n=\frac{1}{\sqrt{2\pi}\,n!}\int_{-\infty}^{\infty}e^{-z^2/2} \, {\rm He}_n(z) \, G(z)\,dz$ where $G(z)=\frac{e^{2\gamma y+1/y}}{y^{\mu+1}} P_{\rm lg}(y,  \tau_0)$ with $z ={(y-y_c)\over \sigma}$, $y_c={2 + \mu \over 2 \gamma}$,  $\sigma =\frac{\sqrt \mu}{2\gamma}$.

 For  $(\tau-\tau_0) \to \infty$, eq.(\ref{px8}) gives  the stationary limit of the maximum eigenvalue density: $P_{\infty}(y)=C_0 \, y^{\mu+1}e^{-2\gamma y-{1\over y}}$ with $C_0$  determined by the normalization condition $\int_0^{\infty} P_{\infty}(y) \; {\rm d}y =1$: $C_0 =(2\left(\frac{1}{2\gamma}\right)^{(\mu+2)/2} K_{\mu+2}(2\sqrt{2\gamma}))^{-1}$. As discussed in \cite{wis-multi},  the solution in eq.(\ref{px8}) is based on some approximations, making it at best a local solution applicable near the peak of the distribution $P_{\rm lg}$ \cite{wis-multi}. Thus, in stationary limit, $P_{\infty}(y)$ is expected to be a good approximation near the peak only.

\vspace{0.1in} 

{\it Principle Component Analysis:} The scree test, an important PCA test to detect significant components of a single Wishart matrix is based on the ratio $r_i = \frac{e_i}{\sum_{j=1}^{N} e_j}$, with $e_i$ as the $i^{\text{th}}$ ordered eigenvalue and $N$ as the total number of eigenvalues and $\sum_{i=1}^{N} r_i^{k} = 1$. The scree test for an ensemble is based on  $\langle r_i \rangle$ i.e the ratio $r_i$ averaged over whole ensemble: $\langle r_i \rangle = \int r_i \; P_{ord} \; {\rm D}\Omega $ where $P_{ord}$ is the {\it jpdf} of ordered eigenvalues (with "ord" implying ordered distribution); it  measures the contribution of the $e_i$ to the total variance, identifying the dominating modes among the ensembles. For cases, where $\sum_{j=1}^{N} e_j$ is constant, $\langle r_i \rangle = \int e_i \; P_{ord} \; {\rm D}\Omega$ with ${\rm D}\Omega \equiv \prod_{i=1}^N {\rm d}e_i$.  A rapid  decay of $\langle r_i \rangle$ with $i$ indicates that only a limited number of principal components account for the majority of the variance and dominate the behavior of the system. In contrast, a slow decay implies a uniformly distributed variation across the components. An important criteria to detect significant components in the standard scree test is the "elbow" of the curve where the eigenvalues seem to level off; the components to the left of the elbow point are termed as  significant. Assuming the eigenvalues ordered as  $x_1 < x_2 < x_3 \ldots < x_N$, their probability density $P_{ord}$ can be given as 
\begin{eqnarray}
P_{ord}(x_1, x_2, \ldots, x_N) =  N! \, P_x(x_1, \ldots, x_N) \; \prod_{n=1}^{N-1}  \Theta(x_{n+1}-x_{n}), 
\label{pord}
\end{eqnarray}
with  $\Theta(x_{n+1}-x_{n})=1$ for $x_{n+1} \ge x_{n}$ and $0$ for  $x_{n+1} < x_{n}$. 
A variation of $\langle r_i \rangle$ in terms of complexity parameter can therefore be derived, in principle, from eq.(\ref{pdl1}).  Although the multiple ordered integration makes the derivation technically complicated, the above relation implies a  complexity parameter formulation of $\langle r_i \rangle$ and thereby the corresponding universality classes.

\vspace{0.2in}

\section{Numerical Study of the multivariate Wishart Processes}

\subsection{ Details of the ensembles} 

As mentioned above, the robustness of the complexity parameter formulation of the spectral statistics of  $\rho(C)$, eq.(\ref{rhoz}), makes it imperative to verify  it by a detailed numerical analysis.  For this purpose, we consider four cases described by eq.(\ref{rhoz}) with their mean $b_{kl}=0$ but   variance  $v_{kl}$ in each case given by a different functional form described later. The choice leads, from eq.(\ref{t1}), a different $(\tau-\tau_0)$ for each case  where $\tau_0$ refers to $\tau$-value for the initial ensemble. As each ensemble is subject to the same matrix constraints class i.e real-symmetric matrix and its positive definiteness, it  can therefore evolve from statistically analogous initial condition; the latter ensures analogous constants of evolution which play an important role in defining the path of evolution in the complexity space \cite{wis-multi}. 

To keep the presentation simple but without loss of generality, we set $\gamma=1$ and assume  that none of the $v_{kl}$ becomes $1$ or $b_{kl}$ becomes zero during the evolution. (As mentioned above If $v_{kl}=1$ for a few $k, l$ pairs during the  evolution,  $q_{kl;1}=0$ for such pairs).

\vspace{0.1in}

{\it (i) Ensemble with uniform off-diagonal variances:} The ensemble density in this case corresponds to  eq.(\ref{rhoz}) with $v_{kl} = (1+\frac{N}{b^2})^{-2} $, $v_{kk}=1$ with $b$ as the free parameter.  With all $b_{kl}=0$ throughout the evolution and all $v_{kl}$ for $k \not=l$ varying with $b$, we have $q_{kl;1}=\frac{1}{(N+\nu) N}$ and $q_{kl;2}=0$. A substitution of the above values  in eq.(\ref{t1}) gives 
\begin{eqnarray}
\tau_1\equiv \tau-\tau_0 = 2\ln\!\left[
\frac{(b^2+N)^2}{(b_0^2+N)^2}
\frac{|2b_0^2+N|}
{|2b^2+N|}
\right] 
\label{tb1}
\end{eqnarray} 
where $b_0$ as the free parameter for the initial ensemble. Choosing $b_0 =\frac{1}{N}$ and in large $N$-limit, the above gives $\tau_1= 2\ln\!\left[\frac{|N|^2\,(b^2+N)^2\,|2+N^3|}{(1+N^3)^2\,|2b^2+N|}\right] $. For brevity, this case is later referred to as the 1-parameter wishart  ensemble or the Brownian wishart ensemble (BWE).

\vspace{0.1in}
{\it (ii) Ensemble with power law decay for the off-diagonal variances:}  
This case corresponds to  eq.(\ref{rhoz}) with 
$v_{kl}=(1+\frac{|k-l|^2}{b^2})^{-2}$, $v_{kk}=1$ and $b_{kl}=0$. For the same reasons mentioned in case (i), here again we have  $q_{kl;1}=\frac{1}{(N+\nu) N}$ and $q_{kl;2}=0$.
The latter on substitution in eq.(\ref{t1}) gives, with $r=|k-l|$,
\begin{eqnarray}
 \tau_1\equiv \tau - \tau_0 ={2\over{N(N+\nu)}} \sum_{r=1}^{N-1} (N-r)\
\ln \!\left[
\frac{
\left( 1 + \frac{r^2}{b^2} \right)^2
\frac{r^2}{b_0^2}
\left( 2 + \frac{r^2}{b_0^2} \right)
}{
\left( 1 + \frac{r^2}{b_0^2} \right)^2
\frac{r^2}{b^2}
\left( 2 + \frac{r^2}{b^2} \right) 
} 
\right]
\label{tp1}
\end{eqnarray}
 Taking $b_0=\frac{1}{N}$ and in large $N$-limit, the above gives
  $\tau_1= {2\over{N(N+\nu)}} \sum_{r=1}^{N-1} (N-r)\
\ln \!\left[\frac{\left( b^2 +r^2 \right)^2 N^2
\left( 2 + N^2r^2\right)}{\left( 1 + N^2r^2 \right)^2\left( 2b^2 + r^2\right) } \right] $. 
This case is subsequently referred to as the power law decaying wishart ensemble (PWE) for brevity. 

An important point worth noting here is following: although this case also has  a single free parameter $b$, the latter's coupling with the distance $r=|k-l|$ (of a given off-diagonal from the diagonal)  gives rise to many effectively distinct ensemble parameters and results in an effectively sparse ensemble. Additionally a variation of $b$ effectively causes a variation of many ensemble parameters i.e  a multiparametric flow in the ensemble parameter space and thereby making it an appropriate testing ground for the complexity parameter formulation.

\vspace{0.1in}

{\it (iii) Ensemble with exponential decay of the off-diagonal variances:}
 This case corresponds to  eq.(\ref{rhoz}) with $v_{kl}=e^{-\frac{|k-l|^2}{b^2}} $, $v_{kk}=1$ and $b_{kl}=0$. 
 As in case (i) and (ii), here again we have  $q_{kl;1}=\frac{1}{(N+\nu) N}$ and $q_{kl;2}=0$.
 Eq.(\ref{t1}) now gives, with $r=|k-l|$, 
\begin{eqnarray}
\tau_1\equiv \tau - \tau_0 = {2\over{N(N+\nu)}} \sum_{r=1}^{N-1} (N-r) \Big[ \ln| F(r,b)| - \ln|F(r,b_0)| \Big] 
\label{te1}
\end{eqnarray} 
where $F(r,b) = \frac{1}{2} \frac{e^{r^2/b^2}}{|1 - e^{r^2/b^2}|}$. 
This case is later referred as exponential decaying wishart ensemble (EWE). As in the case (ii), here again a variation of free parameter $b$ gives rise to a multiparametric flow in the ensemble parameter space.

{\it (iv) Sparse-Wishart ensemble:}
The cases (ii) and (iii)  mentioned above correspond to effectively sparse ensembles. To gain insight about the effect of exact sparsity on the statistics,  we also analyze a sparse Wishart ensembles (SWE), consisting of rectangular random matrices $C$ with many  off-diagonal elements exactly zero. An off-diagonal $C_{ij}$ is chosen to be non-zero if the basis states labeled by indices $i, j$ satisfy specific condition on the distance between them. The diagonals $C_{ii}$  are chosen to be Gaussian random variables with zero mean and standard deviation $\omega$. The non-zero off-diagonals $C_{ij}$ are  Gaussian distributed too with mean $t_{mean}$ and variance $\omega_1$. The ensemble density in this case can  be given by eq.(\ref{rhoz}) with $v_{ii}=\omega$, $v_{ij}=\omega_1$ and  $b_{ij}= t_{mean}$  for $d(i,j)\le {\kappa}$, $v_{ij}=0, b_{ij}=0$ for $d(i,j) > {\kappa}$ where $d(i,j)$ is the distance between basis states $i$ and $j$, determined by the periodic Manhattan-distance criterion. Substitution of these values in eq.(\ref{y}) gives $\tau=-\frac{1}{2(K+N_{hop})\gamma}
\Big[N \ln|1-\gamma\omega^2| + N_{hop}\ln|1-2\gamma\omega_1^2| + 2N_{hop}\ln|t_{\mathrm{mean}}| +c_1\Big]$ where $K=(N+\nu) N$ denotes the total number of entries in $C$-matrix, $N$ is the number of diagonals, and $N_{hop}$ is the number of non-zero off-diagonals. In contrast to previous three cases, the ensemble in this case has more than one free parameters, namely, $\omega, \omega_1, t_{mean}$ and the distance $d$ that can be varied alone or simultaneously to analyze the statistical evolution. Choice of the initial condition with $\omega_1=\omega_0, t_{mean}=t_0$ while keeping diagonal variance $\omega$ fixed now gives 
\begin{equation}
\tau_1\equiv \tau -\tau_0 =\frac{1}{2(K+N_{hop})\gamma}
\Big[N_{hop}\ln \frac{|1-2\gamma \omega_0^2|}{|1-2\gamma\omega_1^2|}+2N_{hop}\ln\frac{|t_0|}{|t_{\mathrm{mean}}| } 
\Big]
\label{eq:tau_final}
\end{equation}
For the regime ($\omega_1 < \omega$, and $\omega_1 \sim \omega$, we consider nearest-neighbor couplings, corresponding to a hopping range of ($\kappa=1$). For strong hopping disorder, characterized by ($\omega_1 \gg\omega$), we extend the hopping range to ($\kappa=10$). This extension increases the number of nonzero matrix elements, resulting in a less sparse ensemble. To further investigate the validity of the formulation of the complexity-parameter, we consider different values of ($\omega_1$), while keeping ($\omega = 1.0$) and the mean hopping amplitude ($t_{\mathrm{mean}}=0.25$) fixed throughout.

\subsection{Numerical Analysis}

    To generate the ensemble of Wishart matrices $W$ for the numerical  analysis, we first generate the  data matrices $C$ of dimensions $1024 \times 784$. Using $W =\frac{1}{N} C . C^{T}$, the above then  leads to  an ensemble of real symmetric positive-semidefinite $W$-matrices of dimension $1024 \times 1024$.  As mentioned above, $b$ acts as a free parameter for BWE, PWE and EWE  that can vary between an  initial value $b_0$ and a final value $b_{\infty}$.  Here the choice  $b_0 = {1 \over N}$ corresponds to an almost diagonal ensemble for each of the three cases BWE, PWE and EWE. In contrast, the choice of $b_{\infty}$(i.e. large values of b)  implies the off-diagonals and diagonals approach  the same order in large $N$ limit for each of the three cases. As a result,  for $b_{\infty}$,  the empirical ensemble average spectral density for the above ensembles  follows the Marcenko-Pastur distribution and thereby  marks the approach of the ensemble to an equilibrium state.    For the physically sparse ensemble (SWE), the ratio $b_s= {\omega_1\over \omega}$ serves as a free parameter, varying between an  initial value $b_{s,0}$, corresponding to \(\omega_1<\omega\)  and a final value $b_{s, \infty}$ (i.e $\omega_1> \omega$) respectively.

For numerical analysis, we use exact diagonalization subroutines to obtain the eigenvalues of $W$-matrices for each of the four ensembles and thereby determine their spectral statistics. The chosen ensemble size ${\mathcal M}$ for each case is optimized such that the total number of available eigenvalues  are sufficient to obtain smooth statistics and, as expected, this varies from one measure to another.  
To verify the complexity parameter formulation, we consider five spectral measures often used for data analysis in applied areas, namely, the averaged spectral density, extremum eigenvalue distribution, the distance measure, principle component analysis and cumulative explained variance analysis. While an explicit complexity parameter formulation for first two measures, namely, spectral density and extremum eigenvalue distribution is derived in \cite{wis-multi}, no such formulation is so far available for the rest of them.   The present work numerically  extends the formulation to these  measures. For clarity, below we discuss each of the five measure separately.

\vspace{0.1in}
{\it Spectral Density analysis: }  In \cite{wis-multi}, the $\tau$-dependent formulation for $R_1$  (normalized to $N$) is derived for many initial conditions. 
The numerical analysis for different initial conditions however requires creation of many ensembles for each case, is time consuming and therefore restricts us to verify the formulation only for one initial condition, namely, a zero centered Gaussian with variance $s^2$: $R_1(e, \tau_0) \approx \frac{a}{\sqrt{2\pi}s}{\rm exp} \left[-{e^2\over 2 s^2}\right]$. The evolved $R_1(e,\tau)$ in this case is \cite{wis-multi} ,
\begin{eqnarray}
R_1(e,\tau) = \frac{a}{\sqrt{2 \pi s^2}}\cdot\frac{{\rm exp} (\tau_1) \,\text{Re}\!\left[w\!\left(\dfrac{e \, {\rm exp} (\tau_1)}{\sqrt{2}s\,v^2}\right)\right]}{|v|^2}
\label{gog2}
\end{eqnarray}
where $w(\zeta) = e^{-\zeta^2}\text{Erfc}(-i \zeta)$, $\zeta = \frac{z}{\sqrt{2}s}$ and  $v = v(e, \tau)$ is a complex function. The latter is obtained  in principle by solving the transcendental equation
$w\!\!\left(\frac{e \, {\rm exp} (\tau_1)}{\sqrt{2}s\cdot v^2}\right) = i  \frac{ 2\sqrt{2}s (v-1)}{a\sqrt{\pi} ({\rm exp} (\tau_1) -1)}$, with $\text{Im}(v)<0$ selecting the physical branch. For arbitrary $\tau_1$, $v$ can be determined by solving  the transcendental equation numerically.  For small $\tau-\tau_0 >0$, eq.(\ref{gog2})  can however be simplified as a Gaussian with shrinking width and  growing height,
\begin{eqnarray}
R_1(x, \tau) 
&=& \frac{a \, e^{\tau}}{\sqrt{2\pi}s} \, e^{-g^2 \, x^2}\!\left[1 - \frac{4\kappa \mu}{\sqrt{\pi}} \; f(g x) + {\kappa^2\mu^2\over \pi}\left(12 \; (f(g x))^2 - \pi e^{-2 g^2 x^2}\right)+O(\mu^3)\right]
\label{gog4}
\end{eqnarray}
with $\mu=e^{\tau}-1$,  $g=\frac{e^{\tau}}{s \sqrt{2}}$ and $f(x)$ as the Dawson function: $f(x) =e^{-x^2}\int_0^x e^{u^2}du$.

 For numerical analysis, it is standard to consider a rescaled density $\langle \rho_e\rangle=\frac{R_{1}(e)}{N} $ that is normalized to one.  Here each ensemble  consists of fifteen $W$ matrices of   size $1024 \times 1024$ (i.e   ${\mathcal M}=15 $  and $N+\nu=1024$)  which is sufficient to obtain smooth statistics for $R_1$. Here as the $W$  matrix has rank \(784\), the remaining \(1024-784=240\) eigenvalues are exactly zero. Consequently, $\langle \rho_e\rangle$ consists of two distinct contributions, \(\rho(e)=\frac{240}{1024}\,\delta(e)+\rho_{\mathrm{cont}}(e)\). The singular contribution at (e=0) is excluded from the fitting procedure; accordingly, the analysis is restricted to the continuous component of the spectrum, $(\rho_{\mathrm{cont}}(e))$.

\begin{figure}[h]
\centering

\includegraphics[width=18cm,height=25cm]{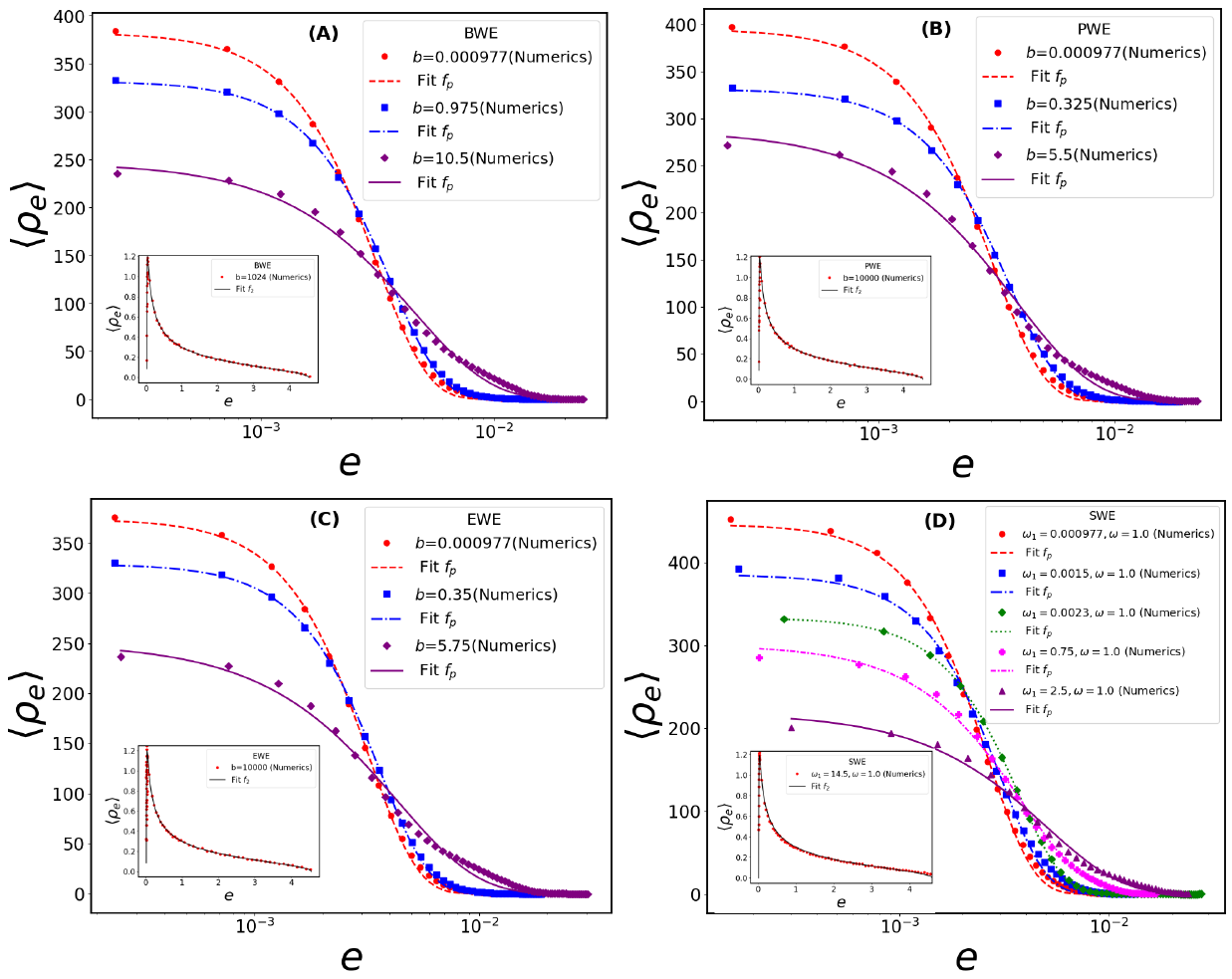}

\vspace{-4.15in}
\caption{{\bf Ensemble averaged spectral density $\langle \rho_e (e, \tau) \rangle$ for ensembles represented by eq.(\ref{rhoz}):}  The figure displays the $\langle \rho_e (e, \tau) \rangle$ behavior for BWE (A), PWE (B), EWE (C), and SWE (D) (with each ensemble  consisting of  $15$ Wishart matrices of dimension $1024 \times 1024$).   The insets in each panel display the comparison of Mar\v{c}enko-Pastur density (labeled as $f_2$) with standard Wishart limit of each ensemble. The details of the fits $f_p$ and values of $\tau-\tau_0$ for each ensemble with different free parameters are given in table I. Our theoretical prediction is confirmed in many cases by a good agreement with numerical data. To illustrate the distinctions between each crossover regime, the horizontal axis is displayed on a logarithmic scale. The insets in each panel display the Mar\v{c}enko-Pastur fits for BWE, PWE, EWE, and SWE, with the horizontal axis on a linear scale.}
\label{density}
\end{figure}

Figure \ref{density} illustrates  the numerically obtained $\langle \rho_e\rangle$ behavior  for BWE, PWE, EWE for four  values of the  free parameter $b$ for each ensemble. For  the initial value $b=b_0$, the $\langle \rho_e\rangle$ behavior is well fitted by the Gaussian form (i.e eq.(\ref{gog4}) after rescaling by $N$ and taking $\tau-\tau_0=0$). 
With $b$ increasing beyond its initial value $b_0$, $\langle \rho_e\rangle$ exhibits a smooth crossover from its initial  state to  the equilibrium regime. As an increase of $b$ corresponds  to an increase in $\tau_1 \equiv \tau-\tau_0$,  the crossover between the two limiting regimes, namely Gaussian and Marcenko-Pastur (with hard lower edge)  is consistent with the theoretical prediction  \cite{wis-multi}. For small $\tau_1 < 1$ values (small $b$), the numerically obtained $\langle \rho_e\rangle$ is well fitted by the theoretically prediction given in eq.(\ref{gog4})  but deviates for $\tau_1 \sim 1$.  Although eq.(\ref{gog2}) gives the exact closed-form solution  in the intermediate-$\tau$ regime, it is in transcendental form and therefore not easy to implement. The lack of theoretical formulation makes it necessary to consider numerical fitting of  the $\langle \rho_e\rangle$ behavior;  based on the insights given in \cite{wis-multi}, we fit the  numerics by generalizing the functional form in eq.(\ref{gog4}),
\begin{eqnarray}
f_p(e,\tau)=\frac{a\,\exp(\tau_1)}{\sqrt{2\pi s^2}}\,
\exp\!\left[-\frac{e^p\exp\!\left(2(\tau_1)\right)}{2s^2}\right]
\label{inter tau}
\end{eqnarray}
where the fitting exponent satisfies $p < 2.0$ in the intermediate-$\tau$ regime.
In the large $b$ limit, the diagonal and off-diagonal entries of the matrix $C$ become almost of the same order. The ensemble in this limit is  expected to approaches basis-independence and therefore the stationary Wishart limit  (i.e equilibrium) with its ensemble-averaged spectral density described by  the universal Mar\v{c}enko-Pastur distribution.

For the physically sparse case, a continuously variation of  $b_s$ numerically reveals  a smooth evolution of $\langle \rho_e\rangle$ from one regime to the other and is consistent with theory. In each of these regimes, the numerical ensemble-averaged spectral density shows very good agreement with the corresponding theoretical prediction. Interestingly, in compared to effective sparse cases mentioned above, the theoretical description in this case captures the spectral behavior over a broad range of relative disorder strengths. The ensemble is statistically expected to approaches the stationary Wishart matrix ensemble in the large $b_s$ regime, where the off-diagonal variance is much larger than that of the diagonal, with its ensemble-averaged spectral density described by the universal Mar\v{c}enko-Pastur distribution. 
An important point worth noting here is the approach of SWE spectrum to  stationarity. While,  in contrast to other three ensembles, a typical matrix in SWE remains physically sparse even in the large $b_s$ limit (indeed the same number of matrix elements remain zero through out the evolution leaving the physically sparse structure of the matrix unaffected), this however does not inhibit the  spectral statistics to vary, passing through various intermediate stages and approaching Mar\v{c}enko-Pastur  limit in the end. Indeed this behavior arises from the variation of effective sparsity due to increasing strength of a typical off-diagonal with $b_s$ and can be explained as follows. A SWE matrix typically has $N$ non-zero diagonals, each of order $\omega$ and $N_{hop}$ non-zero off-diagonals, each of order $\omega_1$. A competition between $\omega$ and $\omega_1$  gives rise to three distinct regimes, namely,  (i) a diagonal dominated effectively sparse regime $\omega>\omega_1$,  (ii) a critical regime with  comparable diagonal and off-diagonal strength i.e  $\omega \sim \omega_1$, and (iii) an off-diagonal dominated effectively extended regime $ \omega<\omega_1$.  With $\tau$ as a measure of the effective sparsity,  $\langle \rho_e\rangle$ for all four ensemble is therefore intuitively expected to undergo an analogous evolution as a function of $\tau$. 
The behavior in figure \ref{density} is a consistent validation of the theoretical framework described in \cite{wis-multi}. 

\vspace{0.15in}

{\it Distance measure $D$:} 
The spectral density $R_1$ depends on the spectral variable $e$ as well as the parameter $\tau$. The analysis presented above focussed on how  $R_1$ varies, for a fixed $\tau$, with  $e$ for four different ensembles. For verification of the complexity parameter formulation, it is necessary to compare the spectral evolution too,  irrespective of the spectral location $e$. One possible route in this context is the consideration of a spectrally averaged measure e.g. the distance measure (also referred as the cumulative $L^1$ distance). Defined as $D(\tau)= \int_{0}^{\infty} \left |I(x,\tau)-I_{\infty}(x)\right| \,dx$, it quantifies the absolute deviation of the cumulative density at a given $\tau$  from the stationary limit. 
Here $I(x,\tau)$ is the cumulative spectral density, defined as $I(x,\tau)=\int_{0}^{x} R_1(t, \tau)\,dt$, with $x$ referring to a rescaled energy: $x=\frac{e}{N}$. (Recalling that $W$ is a positive semi-definite matrix, its eigenvalues are all non-negative, i.e., $\geq 0$, leading to the normalization condition $\int_{0}^{\infty} R_1(t,\tau)\,dt=1$).

To obtain a dimensionless measure for the spectral evolution, $D(\tau)$ is normalized by the reference value $D_0=\int_{0}^{\infty} \left| I_0(x)-I_{\infty}(x) \right|\,dx$ where \(I_{0}\) denotes the initial cumulative probability density at $\Lambda=0$. Referring the normalized spectral distance as $\gamma_1(\tau)$, we have 
\begin{equation}
\gamma_1(\tau) =\frac{D(\tau)}{D_0} =
\frac{\displaystyle\int_{0}^{\infty}
\left|I(x,\tau)-I_{\infty}(x)\right|\,dx
}{\displaystyle\int_{0}^{\infty}\left|I_0(x)-I_{\infty}(x)
\right|\,dx}.
\label{gamma1}
\end{equation}

In the large $\tau$ limit (i.e. at $b=b_{\infty}$ and $\omega_1 \gg \omega$), $R_1$  for the ensembles represented by eq.(\ref{rhoz}) is  predicted to converge to the limiting Mar\v {c}enko–Pastur (MP) distribution,
$R_{1}(e) = N \, f_{\mathrm{MP}}(x)$ with $f_{\mathrm{MP}}(x)=\frac{1}{2\pi c\,x}
\sqrt{(e_{\max}-x)(x- e_{\min})}$,
with $ e\in[e_{\min}, e_{\max}]$, $e_{\min}=(1-\sqrt{c})^2, e_{\max}=(1+\sqrt{c})^2$ and 
 $c=\frac{N+\nu}{N}$. The density $f_{\mathrm{MP}}(e)$ is normalized according to
$\int_{e_{\min}}^{e_{\max}} f_{\mathrm{MP}}(e)\,de=1$.
The corresponding asymptotic cumulative density is defined as $I_{\infty}(e)
=\int_{e_{\min}}^{e} f_{\mathrm{MP}}(t)\,dt$. For our numerical analysis, we  thus choose the continuous part of the limiting MP density as the asymptotic benchmark .

For numerical analysis of  the complexity parameter dependence of $\gamma$, we now consider each ensemble consisting of $15$ matrices of size $N+\nu=1024$ and $N=784$. The latter gives  $c=\frac{1024}{784}\approx1.306$ with  $e_{\min}=(1-\sqrt{c})^2\approx0.0204,  e_{\max}=(1+\sqrt{c})^2\approx4.5916$.  Further, recalling  that in our case $R_1(x, 0)$ is chosen to be  the  normalized half Gaussian density, 
$R_1(x, 0)=\sqrt{\frac{2}{\pi \sigma^2}} \exp\!\left(-\frac{x^{2}}{2\sigma^{2}}\right)$ for $x \geq 0$, we have $I_0(x) = \sqrt{\frac{2}{\pi \sigma^2}} \int_0^x \exp\!\left(-\frac{x^{2}}{2\sigma^{2}}\right) \, {\rm d}x$.

\begin{figure}[h]
\centering

\includegraphics[width=11.5cm,height=10cm]{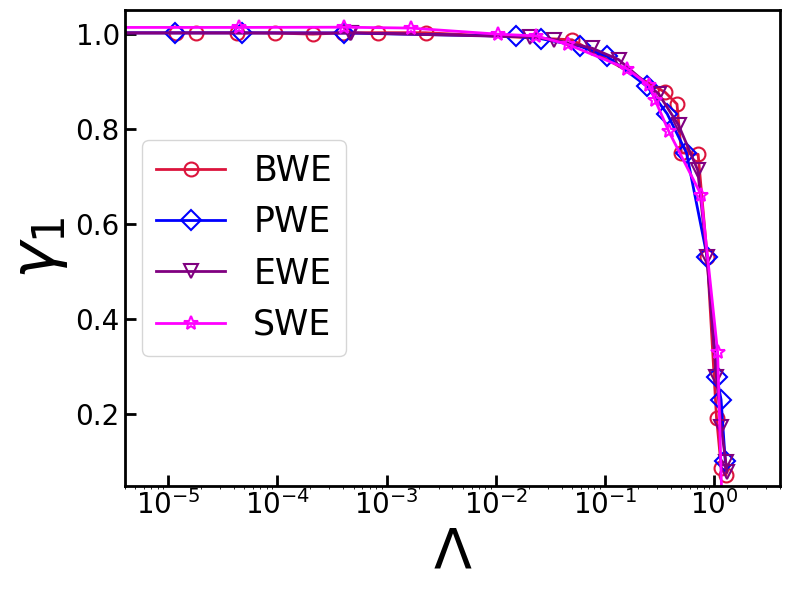}
\vspace{-0.25cm}
\caption{{\bf Evolution of $\gamma_1(\Lambda)$:}
The figure illustrates evolution of the distance measure $\gamma_1(\Lambda)$, defined in eq.(\ref{gamma1}), with respect to rescaled complexity parameter $\Lambda \equiv (\tau-\tau_0)$ for the four matrix ensembles. A particularly significant feature of the figure is the remarkable collapse of the numerical data corresponding to the four distinct ensembles onto a common, universal evolution curve when plotted as a function of $\Lambda$: despite the differences in the sparsity structure of  BWE, PWE, EWE, and SWE, their evolution is described by essentially the same functional dependence on the complexity parameter. The data collapse demonstrates that the apparent ensemble-specific differences can be effectively absorbed into the single evolution variable $\Lambda$ and is consistent with theory in \cite{wis-multi}.}

\label{cdfy}
\end{figure}

 Figure \ref{cdfy} displays a comparison of $\gamma_1(\tau)$-behavior for the four ensembles, with $\tau_1$ varying from $0$ to the stationary limit. A particularly significant feature of the figure is the remarkable collapse of the numerical data corresponding to the four distinct ensembles onto a common, universal evolution curve when plotted as a function of $\tau_1$. Despite the differences in the underlying BWE, PWE, EWE, and SWE, ensemble constructions, their evolution is described by essentially the same functional dependence on the complexity parameter. This data collapse demonstrates that the apparent ensemble-specific differences can be effectively absorbed into the single evolution variable $\tau$.

\vspace{0.2in}

{\it Largest eigenvalue statistics:}  
The universality of the largest eigenvalue distribution for the standard Wishart ensemble is well-known and is given by the Tracy-Widom Density near the peak. 
To analyze whether the   edge universality also exists in the non-equilibrium regime (i.e finite $\tau_1$) and 
can be described by the complexity parameter formulation,  we numerically analyze $P_{lg}(y, \tau)$. We consider the normalized initial distribution
\begin{eqnarray}
P_{lg}(y, \tau_0)=A (y-c)^p e^{-q(y-c)} \Theta(y-c)
\label{pini}
\end{eqnarray}
 with normalization constant $A=\frac{q^{p+1}}{\Gamma(p+1)}$ and $\Theta(x)$ as the step function.  
For  later reference, the mean and variance of the density $P(y,0)=A(y-c)^p e^{-q(y-c)}$ for $y>c$ can be given as 
  $\langle y\rangle_0=c+\frac{p+1}{q}$ and $\operatorname{Var}(y)=\frac{p+1}{q^2}$.

Using the  expression given below eq.(\ref{px8}), the coefficients $C_n$ for the initial density in eq.(\ref{pini})  can be given as $C_n= \frac{2\gamma A}{\sqrt{2\pi \mu} n!} \int_c^\infty (y'-c)^p He_{n}(z(y'))e^{S(y')} \, dy'$ 
with $z(y)=\frac{2\gamma y-(\mu+2)}{\sqrt \mu}$. Substitution of $C_n$ in eq.(\ref{px8}) gives, 
with $\tau_1=\tau-\tau_0$,

\begin{eqnarray} 
P(y,\tau)  & \simeq & \frac{2\gamma A}{\sqrt{2\pi \mu}}  \; 
 \frac{y^{\mu+1}e^{-2\gamma y-y^{-1}}}{\sqrt{1-e^{-4\gamma\tau_1}}} 
  \int_c^\infty (y'-c)^p  \; e^{S(y')} \; {\rm exp}\left[ \frac{ 2r z(y)z(y')-r^2 (z(y)^2+z(y')^2) }{2(1-r^2)} \right]dy'.
\label{png}
\end{eqnarray}

where  $S(y')=-\frac{2\gamma^2}{\mu}(y'-y_c)^2+(2\gamma-q)y'+\frac{1}{y'}-(\mu+1)\ln y'$ with  $r=e^{-2\gamma\tau_1}$ and $y_c=\frac{\mu+2}{2\gamma}$. 

For $\tau-\tau_0 \to \infty$, eq.(\ref{png}) gives the correct stationary limit.
 For Small-\(\tau\) cases, eq.(\ref{png}) can further be simplified, 
\begin{eqnarray}
P(y,\tau)\simeq \frac{A \, \Gamma(p+1) \; \sigma_\tau^p}{\sqrt{2\pi}}  \;
\exp\left[-\frac{(y-c)^2}{4\sigma_\tau^2} - q (y-c)\right]
D_{-p-1}\left(-\frac{y-c}{\sigma_\tau}\right),
\label{pngs}
\end{eqnarray}
where $D_n$ is the parabolic cylindrical function of order $n$ and $\sigma_\tau=\sqrt{\frac{b\tau}{\gamma}}$.
Further using the relation
$D_{-p-1}(-X)\sim\frac{\sqrt{2\pi}}{\Gamma(p+1)} X^p e^{X^2/4}$ for $X \gg1$, 
 eq.(\ref{pngs}) leads to initial distribution for $y-c \gg \sigma_\tau$, recovered away from the threshold $y=c$, 
i.e $P(y,\tau)\simeq A(y-c)^p e^{-q(y-c)}$. Using $D_{-p-1}(0)=\frac{2^{-(p+1)/2}\sqrt{\pi}}{\Gamma((p+2)/2)}$ 
at the threshold $y=c$, we have $P(c,\tau)\simeq \frac{A\,e^{-qc}\Gamma(p+1)} {2^{(p+2)/2}\Gamma((p+2)/2)}
\left(\frac{b\tau}{\gamma}\right)^{p/2}$. The latter in turn gives $\lim_{\tau\to 0^+}P(c,\tau)=0$ for  $p>0$ 
as required by the initial distribution. Thus eq.(\ref{png}) gives a uniform leading short-time approximation, including the boundary layer $(y-c=O(\sqrt{\tau})$ and also  reproduces the prescribed initial profile as $\tau\to0^+$, both away from and at the threshold $y=c$. The above result  assumes fixed $b$ (or sufficiently slow variation of the other factors across the Gaussian width) and $\gamma \tau \ll1 $.

Eq.(\ref{png}) gives a single parametric formulation of the largest eigenvalue probability density for the ensembles represented by eq.(\ref{rhoz}) and with initial condition in eq.(\ref{pini}). To verify the prediction, we now numerically analyze each ensemble of size ${\mathcal M}=2500$ (i.e consisting of $2500$ matrices $W$ each of size $1024 \times 1024$ with $784$ non-zero eigenvalues). For each matrix of a given ensemble, we compute the eigenvalues using standard exact diagonalization software and focus on the largest eigenvalue ${y}$. To make meaningful comparisons with other ensembles and ensuring the focus purely on the intrinsic statistical behavior at the edge, it is desirable to first remove non-universal scaling effects present in the $y$-distribution over the ensemble. Thus we   standardize $y$ by re-centring and rescaling i.e by subtracting its ensemble average  $\left\langle y\right\rangle$ and dividing by the standard deviation $\sigma_{y}$ i.e.
 \begin{equation}
    \lambda_s =
    \frac{y-\left\langle y\right\rangle}
    {\sigma_{y}}.
    \label{eq:standardized_largest_eigenvalue}
\end{equation}

To gain insight how the behavior at the spectral edge changes with sparsity, we  compare $ p(\lambda_s)$ for the four ensembles and seek common features, if any, among them. For example, the collapse of  $p(\lambda_s)$  for different ensembles unto a same curve suggests shared underlying edge behavior and insensitivity to their parametric details. In contrast, a deviation  highlights the role of sparsity on the edge statistics. Indeed, based on eq.(\ref{px8}), $ p(\lambda_s)$ behavior for  any two  ensembles represented by eq.(\ref{rhoz}) is expected to collapse   onto the same curve if they share same $\tau-\tau_0$  and if their initial $p(\lambda_s)$ density is same at $\tau=\tau_0$,  irrespective of difference in their $v, b$ matrices. To proceed further,  therefore,  our first step is to choose the same initial state of $p(\lambda_s)$, namely, eq.(\ref{pini}) for each of the four ensembles. Due to different variance structure, the free parameter values (i.e $b$ for BWE, PWE and EWE and $\omega_1$ for SWE) where this occurs differs from one ensemble to another (given in Table II).

\begin{figure}[h]
\centering
\includegraphics[width=18cm,height=27cm]{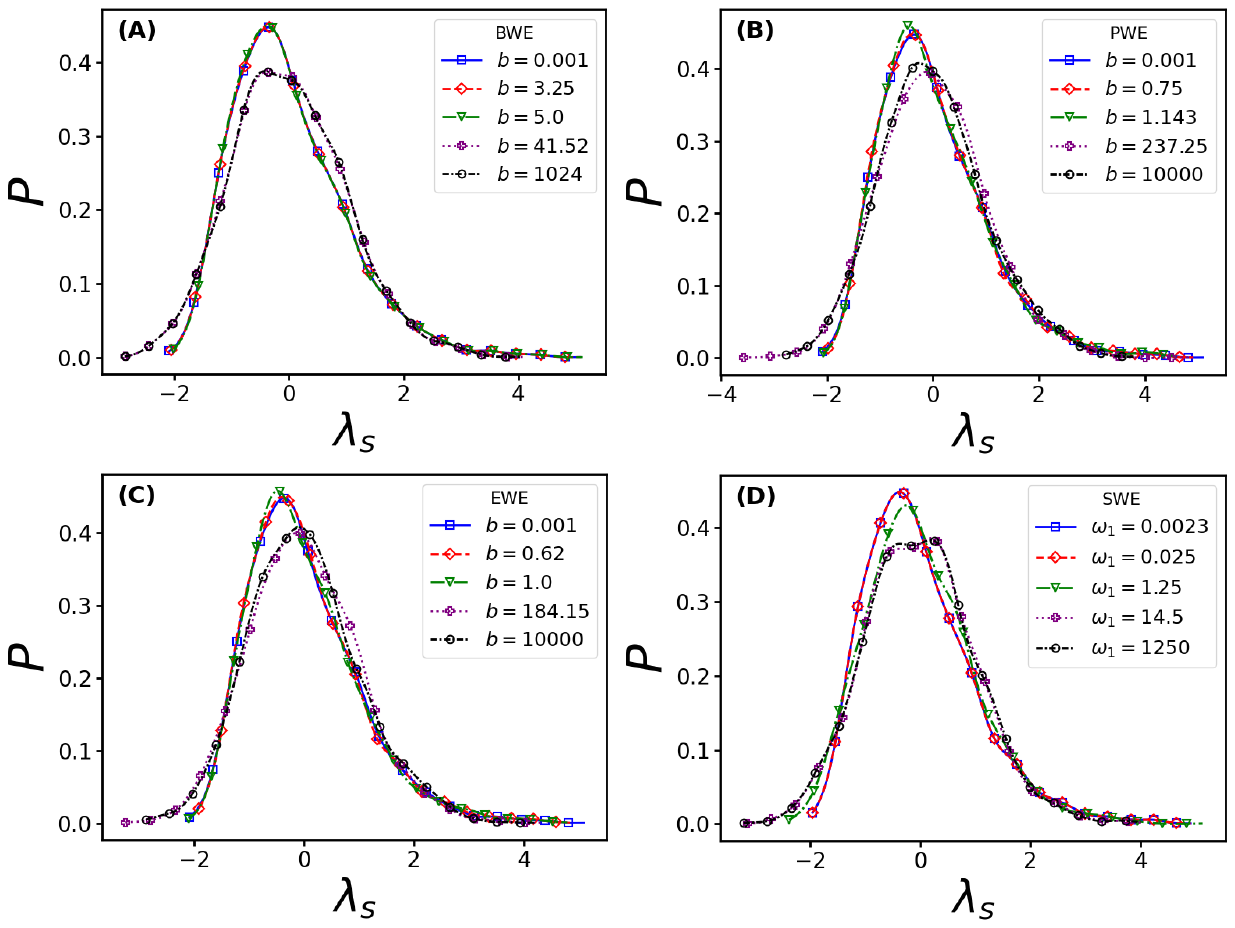}
\vspace{-4.25in}
\caption{{\bf Distribution of largest eigenvalue:}
The figures illustrate the probability density $P(\lambda_s)$ of the largest eigenvalue $y$, recentered and rescaled, for four distinct multiparametric Wishart matrix ensembles; the recentering and rescaling are necessary to compare the extreme spectral fluctuations of different ensembles on a common scale.The four pictures correspond to the BWE (A), PWE (B), EWE (C), and SWE (D) ensembles, respectively. For each ensemble, five sets of free-parameter values are considered, with their corresponding $\tau-\tau_0$-values listed in Table~II. The values of $\langle y \rangle$ and $\sigma_{y}$ for all cases are also given in Table~II.  
As evident from each panel, $P(\lambda_s)$ for a given ensemble but different free parameter values, corresponding to small $\tau-\tau_0$-values, collapse onto the same curve. A noticeable deviation is observed for larger $\tau-\tau_0$-values in each case, indicating $\lambda_s$ sensitivity for sufficiently large values of the free parameters.}
\label{large}
\end{figure}

Figure \ref{large} displays a comparative analysis of $p(\lambda_s)$   for different free parameter values of a given ensemble (with four ensembles displayed in four different  panels); the values of $\left\langle y\right\rangle$ and $\sigma_{y}$ for each case are given in Table II.  All four distributions increase rapidly from the left side, reach a maximum of approximately $p(\lambda_s)\simeq 0.42-0.45$ around $\lambda_s\simeq -0.4$ to $0.0$, and then decrease smoothly toward the right tail. 
A remarkably noteworthy feature of the figure is an almost complete overlap of the distributions  for small $b$-ranges for each effective sparse ensemble: the curves are nearly indistinguishable in the central region and also show analogous behavior in their tails if $b$ remains small.  A similar overlap can be viewed for the $b_s \equiv \frac{\omega_1}{\omega} <1$ and $ \sim o(1)$ in case of physically sparse ensembles. More specifically, changing $b$ and $b_s$ within a small range ($O(1)$) produces almost no visible modification of the shape of $p(\lambda_s)$. The position of the height of the peak and the overall decay toward positive $\lambda_s$ also remain approximately unchanged. Further, as listed in Table II, the mean values and the variances of the distributions for $\tau_1 \equiv (\tau-\tau_0) \ll 1$ (that corresponds to small $b$ and $b_s$ values) remain almost same as that for the initial distribution. The latter is given by $
f_s(y) =
\frac{(y-\theta)^{k-1}}{\Gamma(k)s^k}
\exp\left[-\frac{y-\theta}{s}\right],
\quad y>\theta,
$ (as confirmed by the display in first column of Fig.\ref{largest fit}), with   $\langle y\rangle_0=\theta + ks\approx 0.015$, $\operatorname{Var}(y)=ks^2\approx 10^{-5}$. This is consistent with eq.(\ref{pngs}) implying that the  ensemble parametric combinations, corresponding to small $\tau-\tau_0 \ll 1$, do not alter, at least visibly, the initial form of the spectral-edge statistics (i.e at $\tau-\tau_0=0$).

The above observation that the agreement persists for the centred  and normalized  largest eigenvalues indicates that the observed similarity is not simply a consequence of comparable mean values or variances. Instead, this is consistent with our theory  that the normalized fluctuations of the largest eigenvalue are governed by a common statistical mechanism  for BWE, PWE, and EWE with $b \sim O(1)$ as well as SWE with $b_s \sim O(1)$. Alternatively stated, although the unscaled largest eigenvalues may have different means and fluctuation magnitudes for different values of $b$ and $b_s$, these differences are largely removed by standardization given in Eq.~\eqref{eq:standardized_largest_eigenvalue}. The resulting collapse thus provides evidence for a common edge distribution in small free parameter regime ($b, b_s \sim O(1)$). 

Another  aspect worth noting from figure \ref{large} is the visible asymmetry of the common distribution for small values of the free parameter. The distribution shows a relatively steep increase on the left side of the peak and a comparatively extended right tail. Thus, the standardized  largest eigenvalue does not exhibit a simple symmetric Gaussian profile. The persistence of this asymmetric shape across different finite $b$ and $\omega_1$ values further supports the existence of a robust edge-statistical regime. The distribution observed for $b=b_{\infty}$ for effective sparse cases however shows a clear deformation of this profile, suggesting a change in the underlying correlations that control the extreme eigenvalue fluctuations. A similar tendency is also indicated by the $\lambda_s$-distribution of the physically sparse case i.e SWE.

A sensitivity of $p(\lambda_s)$   to the free parameters can be seen with $b$ or $b_s$ increasing beyond $O(1)$. While  the deviation is noticeable,  for $b < N$, only near the peak of the distribution,  it becomes significant  for large $b \sim N$ values. A qualitatively different behavior is observed for the extreme value at $b \sim N$;  the distribution is now wider, resulting in a slightly shifted lower peak height. The curve also exhibits a more pronounced shoulder in the region around $\lambda_s\approx 0$, indicating that the probability weight is distributed over a wider range of standardized fluctuations of the largest-eigenvalue. The deviation is also visible in the tails, where that distribution does not follow the same decay profile as the four nearly overlapping curves.
We recall that,  in $(\tau-\tau_0) \to \infty$ limit,  eq.(\ref{pdl1}) and thereby $P_{\infty}(y)$  is predicted to approach  the standard Wishart statistics. Previous studies  predict the near peak behavior of the latter to be described by the Tracy-Widom density $f_1(y_s)$,  with $y_s=\frac{y-\mu}{s}$ with $\mu$ and $s$ represent the location and scale parameters of the Tracy--Widom fit 
with $s=c_0^{1/6} {\langle y \rangle}^{2/3} N^{-1/3}$. Here $f_1(s)=\frac{dF_1(s)}{ds}$  with $F_1(s)$ as the cumulative density $F_1(s)=\exp\left[-\frac{1}{2}\int_s^\infty (t-x)q^2(t)\,dt-\frac{1}{2}\int_x^\infty q(t)\,dt \right]$ where $q(x)$ is the solution of the Painlevé II equation $q''(x)=xq(x)+2q^3(x)$ subject to the boundary condition $q(x)\sim \operatorname{Ai}(x)$ for $x\rightarrow+\infty$. 
As illustrated in Figure-\ref{largest fit}, the numerical results for large $\tau$ exhibit good agreement with the Tracy–Widom distribution $f_1(y_s)$. For clarity, the figure shows the raw, unscaled values of the largest eigenvalue.

A weak sensitivity to variation in ensemble parameters is consistent with our theoretical prediction given in eq.(\ref{png}). As clear from the latter,  the non-$\tau$ dependent prefactor governs the peak of the distribution and the  Hermite expansions  describe fluctuations around that peak. The physical reasoning for this behavior follows due to large number of eigenvalues lying near $e=0$ (as clear from the peak of $\rho_e$ near $e=0$. With increasing $b$ or $b_s$, the level repulsion sets in the bulk  causing spreading of the spectrum (as evident from a smaller  $\rho_e$ peak height for large $b$ or $b_s$). This however affects the spectrum up to $O(b)$ mean level spacings,  reaching the edge only for $b \sim N$.

\vspace{0.2in}

{\it Principal component analysis:} 
 To analyze the role of complexity parameter  in dimensionality reduction of the covariance structure, we pursue a PCA for each of the four ensembles for many free parameter values. Each ensemble, consisting of $2500$ matrices of size $1024 \times 1024$, is diagonalized to obtain the ordered spectrum $e_1 \geq e_2 \geq \cdots \geq e_{1024}$ and  the normalized eigenvalue ratios are calculated independently for all $M$ realizations and subsequently averaged over the ensemble: $ \langle {r}_i \rangle=\frac{1}{M} \sum_{m=1}^{M}r_i^{(m)}$ with $M=2500$ and $r_i^{(m)}$ as the normalized contribution of the $i$-th principal component in the $m$-th realization.

\begin{figure}[h]
\centering

\includegraphics[width=18cm,height=27cm]{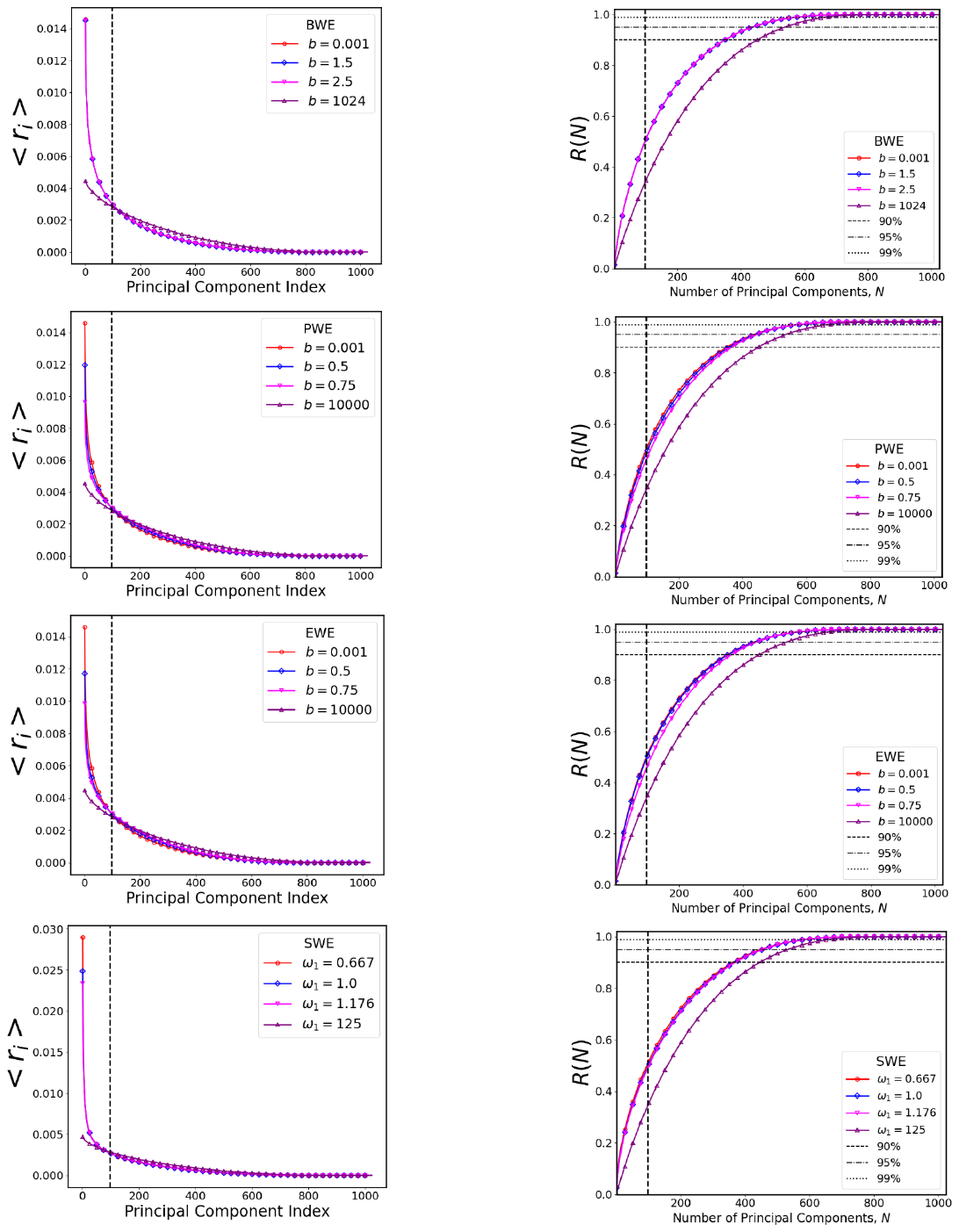}
\vspace{-2.25in}
\caption{{\bf Scree and Cumulative scree plots:}
The figures illustrate the scree plots (left panels) and the corresponding cumulative scree plots (right panels) for BWE (first row), PWE (second row), EWE (third row), and SWE (fourth row), respectively.  A comparison of left fourth panel with top three indicates a clear difference in the nature of the decay of $\langle r_i \rangle$ with increasing principal component index $i$. This is  expected on grounds of the different type of sparsity in the fourth panel in contrast to other three. Detailed results of the analysis for the four ensembles are given in Table III. 
 }

\label{pca}
\end{figure}

Fig.~\ref{pca} displays a direct representation of how the total variance of the covariance matrices is distributed among the principal modes. The left panels of Fig.~\ref{pca} display the resulting scree spectra, $\langle r_i \rangle$ with $i$ as  the principal component index), for three small values of the free parameter $b$ in the effective sparse cases (BWE, PWE, and EWE), and for $b_s$ in the physical sparse case (SWE). For comparison, the figure also presents the corresponding behavior in  the standard Wishart limit; note the free parameter values for the latter limit vary with the ensemble: $b_{\infty}=1024$ for BWE, $b_{\infty}=10^4$ for both PWE and EWE, and $b_{s,\infty} \sim 125$ for SWE. 
In all cases, the ratio $\langle r_i \rangle$ decreases monotonically with increasing principal component index $i$. The strongest decrease occurs among the leading principal components, implying that the largest eigenmodes contain a disproportionately large contribution to the total variance. At larger $i$ values, the decay becomes progressively slower, producing a long spectral tail in which each individual mode contributes only a small fraction of the total variance. Denoting $N_{\mathrm{PC}}$ as the number of principal components at which a characteristic crossover between these two regimes occurs, we observe $N_{\mathrm{PC}}=98$, the latter marked by a vertical dashed line, for both effective and physically sparse cases. The spectral behavior on either side of the point $N_{\mathrm{PC}}$ in figure~\ref{pca} (left panel) suggests two qualitatively different regimes. For $i\lesssim 80$-$100$,  $\langle r_i \rangle$ decreases relatively rapidly, indicating  the dominant role of the leading principal components  for the significant covariance structure. Beyond  $i\sim100$, $\langle r_i \rangle$ enters a substantially slower-decaying regime where successive principal components account for progressively smaller fractions of the total variance. As clear from each left panel, $N_{\mathrm{PC}} \simeq 98$ marks the  range separating the dominant lower-order modes from the higher-order spectral tail for each of the four cases. An important noticeable tendency here is the broadness of the crossover rather than sharp localization at a single principal-component index. The spectrum does not exhibit an abrupt discontinuity or a mathematically unique knee (elbow point) at $i=98$; rather, the change in the slope occurs gradually over a range of approximately $i\sim80$-$120$. The value $N_{\mathrm{PC}} \simeq 98$ can therefore be interpreted as a representative characteristic scale of the spectral crossover rather than an exact boundary between relevant and irrelevant modes.

Figure~\ref{pca} indicates  a notable $b$-dependence  in the leading part of the spectrum for effective sparse cases (i.e., BWE, PWE, and EWE). For small $b$, the first principal component $r_1$ accounts for approximately $0.010 - 0.0145$ of the total variance, and the corresponding spectra are very similar over the leading portion of the eigenvalue distribution. Within this range of $b$, the dominant covariance modes therefore exhibit a relatively similar spectral organization. Although a small deviation among the three curves become apparent at intermediate and higher $i$ values, their overall decay behavior remains comparable. For SWE with  $b_s = 0.667-1.176$, $r_1$ accounts for approximately $ 0.024-0.029$ of the total variance;  in addition the decay with increasing $i$ is relatively rapid in this case. 

In contrast, the scree spectrum in the equilibrium limits of the above ensembles  exhibits behavior that is distinctly different from their smaller $b$ and $b_s$ cases. The leading eigenvalue contribution for BWE, PWE, and EWE for $b \to b_{\infty}$ is now reduced to approximately $r_1\simeq 0.0044$, and for SWE, at $b_s \to b_{s, \infty}$, to $r_1\simeq 0.005$; both values are substantially below the corresponding values for the smaller-$b, b_s$ cases. The reduction indicates that the total variance is less concentrated in the first principal component when $b \to b_{\infty}$ and $b_s \to b_{s, \infty}$. Instead, a larger fraction of the total variance is distributed among higher-order modes. Based on $b, b_s-\tau_1$ relations given in eqs.(\ref{tb1},\ref{tp1},\ref{te1},\ref{eq:tau_final}), the above behavior can be described in terms of $\tau_1$, thereby permitting a direct comparison of the scree spectrum of the four ensembles: the behavior at $\tau_1 \to \infty$ to decay more gradually and become larger than those for smaller $\tau_1$ values over a substantial portion of $i$-range.  This in turn indicates a tendency towards a redistribution of the covariance variance as $\tau_1$ increases: for smaller  $\tau_1$, a comparatively larger fraction of the total variance is concentrated in the leading eigenmodes, while, for $\tau_1 \to {\infty}$, the variance is distributed more broadly over the principal-component spectrum. In terms of dimensionality, this corresponds to a more compact covariance representation for the smaller-$\tau_1$ ranges and a higher effective dimensionality for $\tau_1 \to \infty$ cases. The $\tau_1$ formulation of the scree spectrum can therefore provide a useful  quantitative measure of how the complexity of the covariance structure changes with the complexity parameter.  Although a $\tau$-governed  evolution equation for $\langle r_i \rangle$ is derived in \cite{wis-multi}, its explicit solution is not currently available. 
The current numerical results can however be used to predict an approximate solution.

 The distinction between the spectrum for finite $\tau_1$ (i.e  $b$ and $b_s$) from those at $\tau_1 \to \infty$ (i.e $b_{\infty}$, $b_{s, \infty}$), is particularly evident for the intermediate $i$-ranges. Although the leading eigenvalue for all four ensembles in large $\tau_1$ limit is smaller, its eigenvalue spectrum remains relatively elevated at larger values of index $i$. This behavior is consistent with a redistribution of spectral weight from the dominant modes toward subleading modes. The parameter dependence (i.e sensitivity to system conditions) can not therefore be characterized solely by the largest eigenvalue; rather, the complete spectral shape must be considered to quantify the effective dimensionality of the Wishart matrix. 
 
 The above scree analysis  leads to two complementary observations. First, all covariance matrices possess a strongly non-uniform eigenvalue spectrum, with the leading principal components carrying substantially larger fractions of the total variance than the higher-order modes. Second, the distribution of variance among these modes depends systematically on $\tau_1$, with  cases for $\tau_1 \to \infty$ displaying a noticeably broader eigenvalue distribution than the small $\tau_1$  cases. The characteristic crossover near $N_{\mathrm{PC}}\approx 98$ provides a useful spectral scale for identifying the onset of the slowly varying tail.

\vspace{0.2in}

{\it  Cumulative explained variance analysis:}  While each principal component (PC) or factor explains a specific, smaller fraction of the total dataset variance, a quantitative determination of the optimal truncation dimension can additionally be obtained from an  information retention measure, namely, the cumulative explained variance (CEV). 
 Defined as  $R(n) = \sum_{i=1}^{n}{r}_i$, the CEV gives the fraction of the total variance represented by the first $n$ principal components and thereby determines how much of the original dataset's total information is retained as the components are added. For CEV reaching a value like $0.95$ (or $95\%$) implies the selected components preserve $95 \%$ of the variability of the original features. It helps one pick the smallest number of components needed while discarding noise and redundant dimensions; the common tool is to select enough components to cross a target cutoff, such as $90\%$ or $95\%$ of total variance. In particular, a truncation dimension can be defined by requiring $R(n)$ to exceed a prescribed threshold, such as $90\%$, $95\%$, or $99\%$. This criterion provides an objective measure of the effective dimensionality and can be used alongside the scree-plot crossover. The value $N_{\mathrm{PC}}\simeq98$ identified from the scree spectrum therefore  refers to a characteristic crossover scale while the cumulative-variance criterion determines the number of principal components required for a specified variance-retention accuracy (as indicated in right panels of Figure \ref{pca})). Detailed results of this analysis for the four ensembles are given in Table III.

Overall, the above analysis demonstrates that the covariance matrices are effectively structured by a hierarchy of principal modes rather than by an approximately uniform distribution of variance across all $1024$ basis states. The rapid decay of the leading eigenvalues indicates the presence of dominant covariance modes, while the long spectral tail reflects increasingly weak contributions from higher-order modes. The systematic modification of this spectral hierarchy with $\tau_1$, particularly the substantially flatter spectrum observed for $\tau_1 \to \infty$,  demonstrates that the decay parameter controls the effective dimensionality and the distribution of variance across the covariance eigenmodes.

\vspace{0.2in}

\begin{figure}[h]
\centering

\includegraphics[width=18cm,height=26cm]{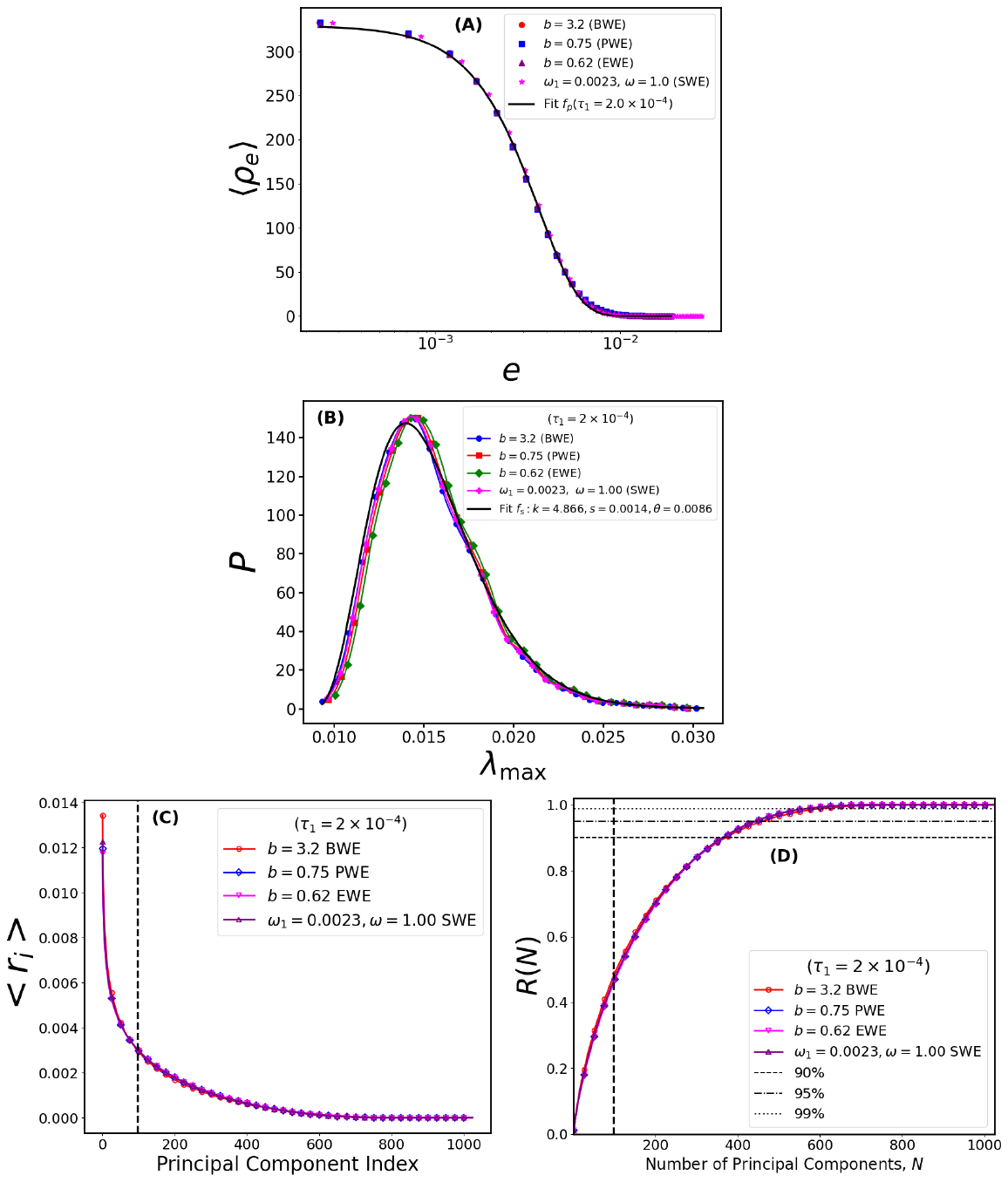}
\vspace{-2.25in}
\caption{{\bf Universal Spectral Evolution:}
The figure displays a comparison of the statistical measures for four ensembles under variation of the complexity parameter, $\tau_1$. Picture (A) compares the ensemble-averaged spectral density, which captures the global distribution of eigenvalues and reveals the overall spectral structure of the system. The second picture (B) shows the distribution of the largest eigenvalues, presented in their original, unscaled form, thereby preserving the intrinsic scale of the spectral edge and allowing us to examine its behavior across different ensembles. The fits $f_p$ and  $f_s$ in the first and second picture correspond to theoretical predictions  \cite{wis-multi}:
$f_p=. \frac{2 {\rm exp}(\tau_1)}{\sqrt{2 \pi \sigma^2}} \; {\rm exp} \left(- \frac{{\rm exp}(\tau_1) \; e^2}{2 \sigma^2} \right)$ and
 $f_s(y) = \displaystyle \frac{(y-\theta)^{k-1}}{\Gamma(k)s^k}\exp\left[-\frac{y-\theta}{s}\right],\quad y>\theta,$ with $k=4.866$, $s=0.0014, \theta=0.0086$ and $y=\lambda_{\mathrm{max}}$.
The picture (C) and (D) of the third row displays the comparison of the scree plots and cumulative scree plots respectively, for four ensembles for entire $\tau_1$ range. A striking feature of these results is the systematic collapse of each measure  onto a common path for $\tau_1$. The collapse suggests that the distinct ensembles, despite their potentially different microscopic characteristics, exhibit a common spectral evolution governed predominantly by the complexity parameter. } 

\label{same tau}

\end{figure}

{\it Universality of evolution-path:}
In addition to  the prediction for the spectral statistics analogy for different ensembles at a specific $\tau_1$ value that is same for all, eq.(\ref{pdl1}), also predicts them to follow same evolutionary path as the complexity parameter varies (assuming the ensembles subjected to same symmetry constraints). The analysis presented above however compares the statistical measures of the four ensembles for fixed values of free parameters that lead to same $\tau_1$ (except for  the distance measure displayed in figure \ref{cdfy}). To rule out that the analogy described in figures is not merely an accidental coincidence, we numerically compare the measures  for entire $\tau_1$ governed evolution. The results displayed in figure \ref{same tau} confirm systematic collapse of the evolution of the ensemble-averaged spectral densities, largest-eigenvalue distributions, and scree curves onto a common path in complexity space. The top two rows of the figure also display a good agreement with corresponding theoretical predictions in \cite{wis-multi}:
$f_p= \frac{2 {\rm exp}(\tau_1)}{\sqrt{2 \pi \sigma^2}} \; {\rm exp} \left(- \frac{{\rm exp}(\tau_1) \; e^2}{2 \sigma^2} \right)$ and
 $f_s(y) = \frac{(y-\theta)^{k-1}} \, {\Gamma(k)s^k} \, \exp\left[-\frac{y-\theta}{s}\right],  \qquad y>\theta$ with $k=4.866$, $s=0.0014$, $\theta=0.0086$. While a theoretical prediction for PCA is not currently available,  the observed collapse in both panels of third row reconfirms that the spectral evolution is governed primarily by the common complexity scale rather than by the specific microscopic details of the individual ensembles.

In addition, the quantitative  analogy of SWE behavior  with BWE, PWE and EWE indicates that the spectral statistics is governed by the effective sparsity and not by physical sparsity. Indeed the consistency across four different spectral measures analyzed above provides strong evidence that the complexity parameter captures the dominant features of the spectral evolution and acts as an effective variable for describing the transition from an arbitrary initial state to standard Wishart limit. 

An important point worth indicating here is as follows. In the present study, we have  focussed on one-point spectral measures only, with $\tau_1$ as the complexity parameter governing their evolution. For consideration of the universality classes among two and higher order measures e.g. spacing distribution etc, $\tau$ needs to be rescaled by the local mean level spectral density to capture the local fluctuations.  As discussed in \cite{wis-multi} the rescaled parameter $\Lambda$  provides a natural measure for comparison of the spectral properties of the different ensembles within a common framework.


\clearpage

\clearpage
\begin{figure}[ht]
\centering

\vspace{-0.25in}

\includegraphics[width=19cm,height=25cm]{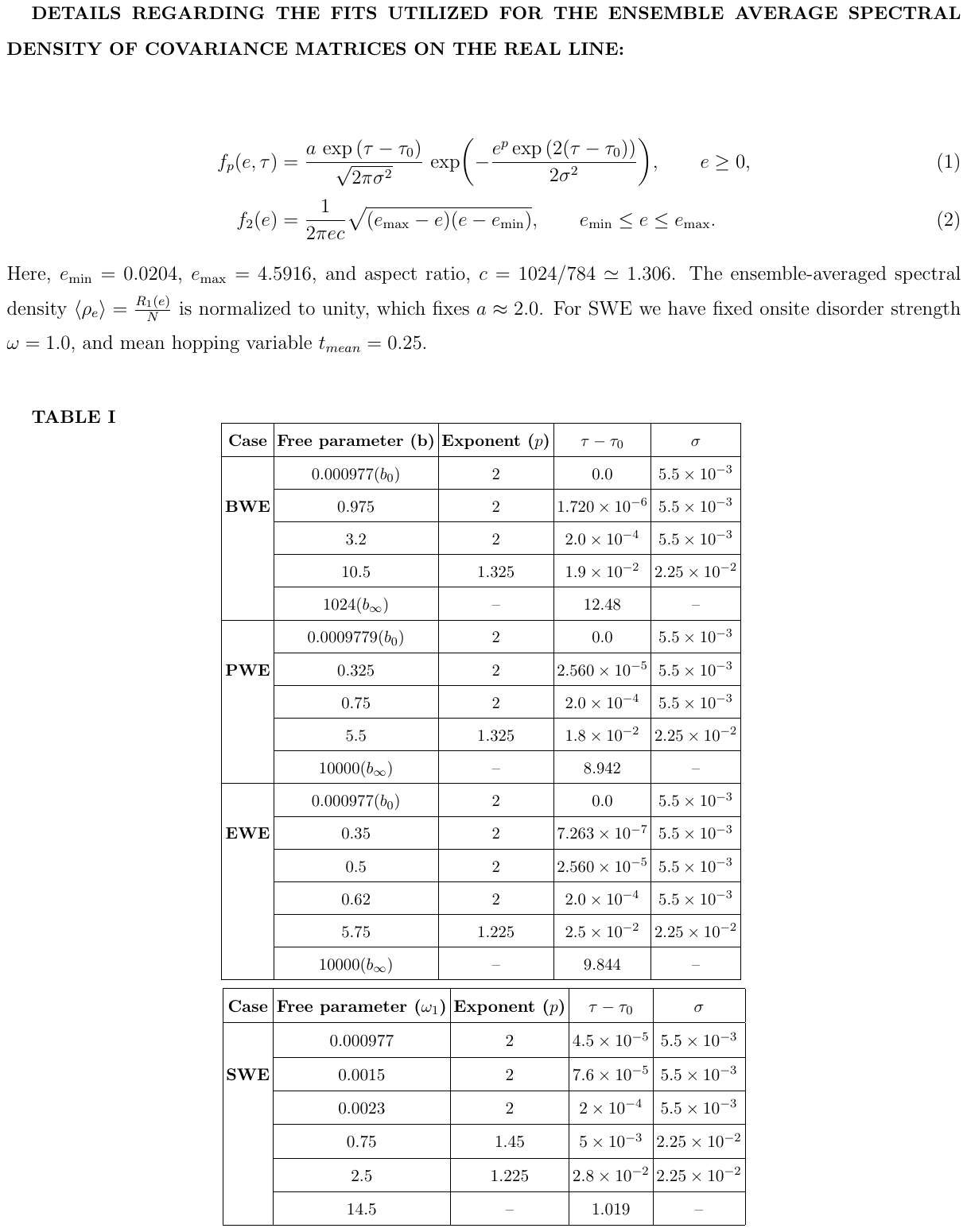}
\vspace{-1in}

\label{tcomp}
\end{figure}

\clearpage

\clearpage

\clearpage

\section*{Table II}
\begin{figure}[h]
\centering

\includegraphics[width=18cm,height=27cm]{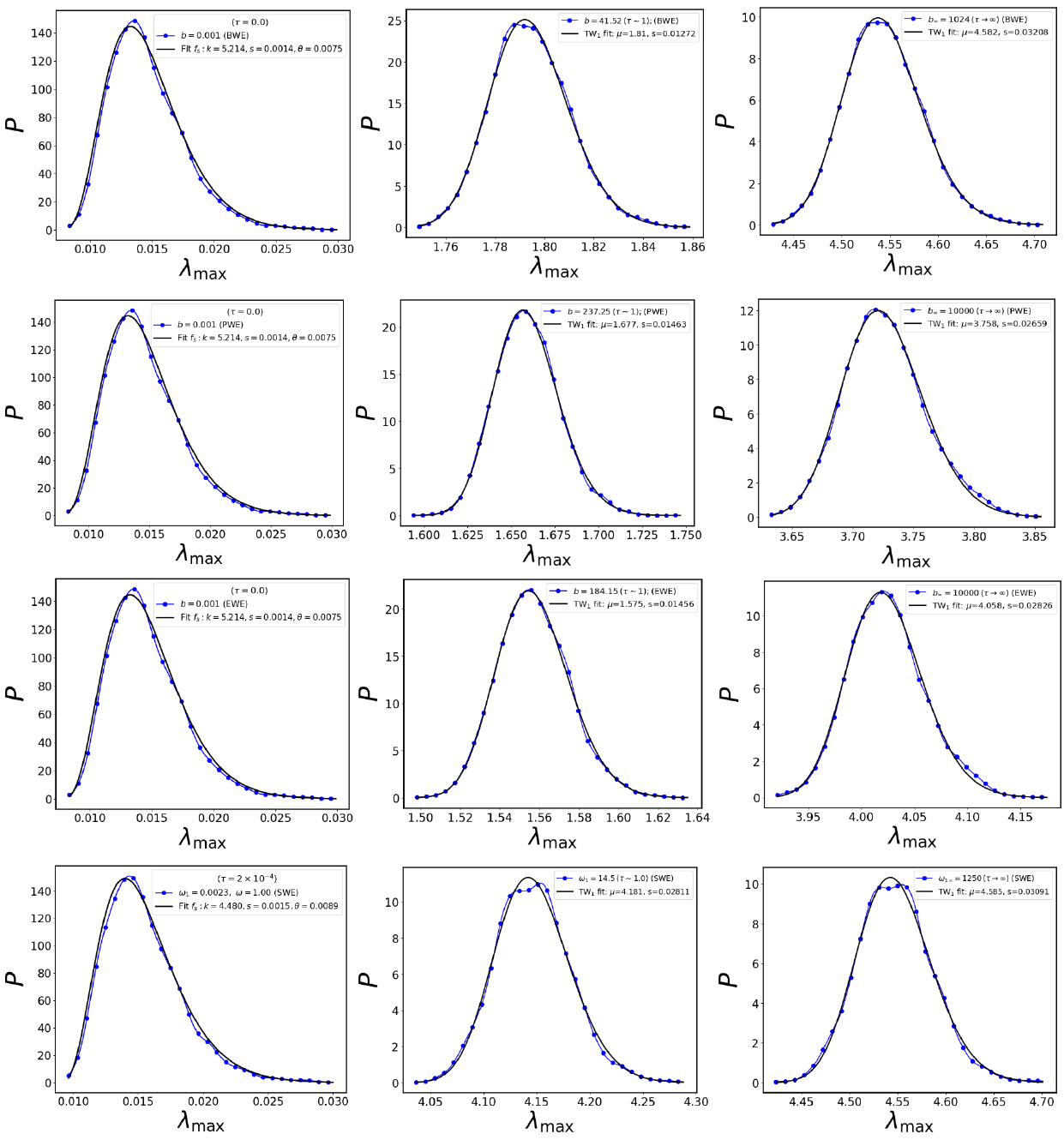}
\vspace{-2.5in}
\caption{\justifying{\bf Probability distribution of largest eigenvalue:}
The distributions of the largest eigenvalues, presented in their original (unscaled) form to preserve the intrinsic scale of the spectral edge, are shown for three distinct regimes of the parameter $\tau_1$: the small-$\tau_1$ regime ($\tau_1 \sim 0$, first column), the intermediate regime ($\tau_1 \sim 1.0$, second column), and the large-$\tau_1$ limit ($\tau_1 \to \infty$, third column). This representation facilitates a direct comparison of the spectral-edge behavior across different ensembles. The results are presented for BWE (first row), PWE (second row), EWE (third row), and SWE (fourth row). The numerical distributions are compared with the corresponding theoretical fits. In the small-$\tau_1$ regime, the distributions are fitted using the shifted Gamma density,
$
f_s(y) =
\frac{(y-\theta)^{k-1}}{\Gamma(k)s^k}
\exp\left[-\frac{y-\theta}{s}\right],
\quad y>\theta,
$
whereas, in the intermediate and large-$\tau_1$ regimes, the distributions are compared with the appropriately scaled Tracy-Widom distribution of index $\beta=1$,
$
TW_1(y) =
\frac{1}{s}
f_1\left(\frac{y-\mu}{s}\right),
\quad s>0.
$
Here, $\theta$, $k$, and $s$ denote the shift, shape, and scale parameters of the Gamma distribution, respectively, while $\mu$ and $s$ represent the location and scale parameters of the Tracy-Widom fit. The fitted parameter values are indicated in the corresponding figure panels.}

\label{largest fit}
\end{figure}

\vspace{-0.23cm}
\noindent{The table displays the values for the ensemble average 
$\langle y\rangle$  and  standard deviation \textbf{$\sigma_y$ }} of the largest eigenvalue $y$ 
for four ensembles displayed in figure \ref{large}, along with their $\tau_1$-values.
For the SWE case, only $\omega_1$ varies while 
$\omega$ and $t_{\mathrm{mean}}$ are kept fixed at $\omega=1.0$ and 
$t_{\mathrm{mean}}=0.25$. Further the mean values and variances for the cases with $\tau \ll 1$ are close to
$\langle y\rangle_0=\theta + ks\approx 0.015$, $ \operatorname{Var}(y)=ks^2\approx 10^{-5}$ so $\sigma_y=\sqrt{k}s\approx 0.003$ (see figure -\ref{largest fit}); the latter values correspond to initial distribution for $\tau-\tau_0=0$ i.e $
P(y) =
\frac{(y-\theta)^{k-1}}{\Gamma(k)s^k}
\exp\left[-\frac{y-\theta}{s}\right],
\quad y>\theta,
$ with $y$ as the largest eigenvalue.
\begin{table}[H]
\centering
\resizebox{0.65\textwidth}{!}{%
\begin{tabular}{|c|c|c|c|c|}
\hline
\textbf{Case} & \textbf{Free Parameter ($b$)} & \textbf{$\tau-\tau_0$} & \textbf{$\langle y \rangle$} & \textbf{$\sigma_{y}$} \\
\hline

\multirow{4}{*}{\textbf{BWE}}
& $0.001$&  $ 0.0$ & 0.015 & 0.003\\
\cline{2-5}
& $3.25 $&  $2.084\times10^{-4}$ & 0.015 & 0.003 \\
\cline{2-5}
& $5.0$&  $1.136\times10^{-3}$ & 0.031 & 0.016 \\
\cline{2-5}
& $41.52$&  $1.0$ & 1.794 & 0.016 \\
\cline{2-5}
& $b_{\infty}=1024$&  $ 12.480$ & 1.141 & 0.01\\
\hline

\multirow{4}{*}{\textbf{PWE}}
& $0.001$&  $ 0.0$ & 0.015 & 0.003\\
\cline{2-5}
& $0.75$&  $ 4.073\times 10^{-4}$ & 0.016 & 0.003 \\
\cline{2-5}
& $1.143$&  $ 1.215\times 10^{-3}$ & 0.018 & 0.003 \\
\cline{2-5}
& $237.25$&  $ 1.0$ & 1.66 & 0.018 \\
\cline{2-5}
& $b_{\infty}=10000$&  $ 8.942$ & 3.727 & 0.034\\
\hline

\multirow{4}{*}{\textbf{EWE}}
& $0.001$&  $ 0.0$ & 0.015 & 0.003\\
\cline{2-5}
& $0.62$&  $ 2.0\times 10^{-4}$ & 0.015 & 0.003 \\
\cline{2-5}
& $1.0$&  $ 1.0\times 10^{-3}$ & 0.018 & 0.003\\
\cline{2-5}
& $184.15$&  $ 1.0$ & 1.557 & 0.018 \\
\cline{2-5}
& $b_{\infty}=10000$&  $ 9.844$ & 4.024 & 0.036\\
\hline
\hline
\textbf{Case} & \textbf{Free parameter ($\omega_1$)} & \textbf{$\tau-\tau_0$} & \textbf{$\langle y\rangle$} & \textbf{$\sigma_{y}$} \\
\hline
\multirow{4}{*}{\textbf{SWE}}
& $0.0023$&  $2.0\times10^{-4}$ & 0.015 & 0.003\\
\cline{2-5}
& $0.025$&  $ 6.21\times 10^{-4}$ & 0.015 & 0.003\\
\cline{2-5}
& $1.25$&  $ 7.25\times 10^{-3}$ & 0.067 & 0.013\\
\cline{2-5}
& $14.5$&  $ 1.019$ & 4.146 & 0.035\\
\cline{2-5}
& $\omega_{1\infty}=1250$&  $ \to \infty$ & 4.547 & 0.038\\
\hline

\end{tabular}%
}
\end{table}
\clearpage

\clearpage

\clearpage
\vspace{-0.5cm}
\section*{Table III}
\vspace{-0.5cm}
\noindent{The table displays $R(N)$ values 
for four ensembles displayed in figure \ref{pca}, along with their free parameter values.
Here again only $\omega_1$ varies for  SWE case while 
$\omega$ and $t_{\mathrm{mean}}$ are kept fixed ($\omega=1.0$ and 
$t_{\mathrm{mean}}=0.25$).}
\begin{table}[H]
\centering
\resizebox{0.80\textwidth}{!}{%
\begin{tabular}{|c|c|c|c|c|c|c|c|}
\hline
\textbf{Case} & \textbf{Free parameter ($b$)} &
\multicolumn{2}{c|}{\textbf{90\%}} &
\multicolumn{2}{c|}{\textbf{95\%}} &
\multicolumn{2}{c|}{\textbf{99\%}} \\
\hline
& & \textbf{$N$} & \textbf{$R(N)$} &
    \textbf{$N$} & \textbf{$R(N)$} &
    \textbf{$N$} & \textbf{$R(N)$} \\
\hline

\multirow{4}{*}{\textbf{BWE}}
& $0.001$ & 350 & 0.900679 & 435 & 0.950433 & 577 & 0.990071 \\
\cline{2-8}
& $1.5$ & 350 & 0.900321 & 435 & 0.950163 & 578 & 0.990073 \\
\cline{2-8}
& $2.5$ & 351 & 0.900433 & 436 & 0.950134 & 580 & 0.990114 \\
\cline{2-8}
& $3.2$ & 395 & 0.900304 & 487 & 0.950289 & 639 & 0.990100 \\
\cline{2-8}
& $1024$ & 451 & 0.900128 & 537 & 0.950048 & 671 & 0.990036 \\
\hline

\multirow{4}{*}{\textbf{PWE}}
& $0.001$ & 350 & 0.900679 & 435 & 0.950433 & 577 & 0.990071 \\
\cline{2-8}
& $0.5$ & 357 & 0.900507 & 440 & 0.950149 & 578 & 0.990146 \\
\cline{2-8}
& $0.75$ & 365 & 0.900759 & 445 & 0.950463 & 577 & 0.990106 \\
\cline{2-8}
& $10000$ & 449 & 0.900687 & 535 & 0.950268 & 670 & 0.990126 \\
\hline

\multirow{4}{*}{\textbf{EWE}}
& $0.001$ & 350 & 0.900679 & 435 & 0.950433 & 577 & 0.990071 \\
\cline{2-8}
& $0.5$ & 353 & 0.900361 & 437 & 0.950022 & 578 & 0.990111 \\
\cline{2-8}
& $0.62$ & 363 & 0.900723 & 441 & 0.9500430 & 575 & 0.990120 \\
\cline{2-8}
& $0.75$ & 364 & 0.900729 & 443 & 0.950434 & 574 & 0.990121 \\
\cline{2-8}
& $10000$ & 450 & 0.900324 & 536 & 0.950104 & 671 & 0.990149 \\
\hline
\textbf{Case} & \textbf{Free paramter ($\omega_1$)} &
\multicolumn{2}{c|}{\textbf{90\%}} &
\multicolumn{2}{c|}{\textbf{95\%}} &
\multicolumn{2}{c|}{\textbf{99\%}} \\
\hline
& & \textbf{$N$} & \textbf{$R(N)$} &
    \textbf{$N$} & \textbf{$R(N)$} &
    \textbf{$N$} & \textbf{$R(N)$} \\
\hline
\multirow{4}{*}{\textbf{SWE}}
& $ 125$ & 446 & 0.900569 & 532 & 0.950405 & 666 & 0.990012 \\
\cline{2-8}
& $ 1.176$ & 370 & 0.900710 & 455 & 0.950338 & 594 & 0.990127 \\
\cline{2-8}
& $ 1.0$ & 368 & 0.900635 & 453 & 0.950150 & 593 & 0.990111 \\
\cline{2-8}
& $ 0.667$ & 362 & 0.900675 & 448 & 0.950183 & 590 & 0.990096 \\
\cline{2-8}
& $ 0.0023$ & 360 & 0.900172 & 442 & 0.950168 & 574 & 0.990030 \\
\hline

\end{tabular}%
}
\end{table}

\clearpage

\clearpage

\section{Conclusion}

In the end, we summarize with our main results and open questions. With objective to verify the universal aspects of multiparametric  Wishart processes predicted in \cite{wis-multi}, we have numerically analyzed the statistical response of many spectral measures to varying ensemble parameters; the  measures are chosen so as to give insights in the bulk spectrum as well as its edge behavior and also reveal the dominant eigenvalues in the ensemble. Our analysis, based on four ensembles representing effectively sparse Wishart matrices as well as physically sparse ones,
provides a strong numerical evidence in support of the theoretical prediction  in \cite{wis-multi} that the spectral evolution is controlled predominantly by the collective complexity of the ensembles rather than by their specific microscopic details. Thus, the numerically observed agreement among the BWE, PWE, EWE and SWE results reinforces the universality of the complexity-parameter description and demonstrates that $\tau$ provides a unified framework for characterizing the evolution of spectral statistics across different multiparametric covariance matrix ensembles.
The complexity parameter  therefore provides an effective coordinate for characterizing, comparing, and controlling complex systems on the basis of their spectral statistics. 

The present numerical analysis is confined to spectral correlations only and does not analyze the role  complexity parameter can potentially play in the evolution of eigenfunction statistics as the system parameters change.  With eigenfunctions describing the relevant directions of the dynamics as system parameters change, a complexity parameter formulation of the eigenfunctions is also relevant for principle component analysis. In addition, it is also relevant to seek whether similar universality classes can also be identified for dynamical processes leading to stochastic dynamics in the space of positive definite but non-Wishart matrices or Wishart matrices subjected to additional discrete symmetry constraints. Another important direction requiring a detailed analysis is to seek and infer the potential insights the  complexity parameter based universality classes can give in context of real physical applications e.g. in the domain of quantum information, neural networks, data analysis etc.

The significance  and implications of the complexity parameter formulation of the spectrum are wide ranging. 
For many realistic applications e.g. communication networks, financial networks, power grids, sensor networks, etc., covariance matrices are routinely constructed from high-dimensional measurements and the eigenvalue spectrum can be  complicated. The possibility of reducing the spectral information to $\tau$ implies $ \text{high-dimensional data} \rightarrow \text{Wishart matrix} \rightarrow \text{spectrum} \rightarrow \tau$. 
The implication is useful because $\tau$ could be much easier to track than the entire spectrum.

In manufacturing related  applications, many physical variables e.g. temperature, pressure can fluctuate simultaneously, thereby affecting the correlation/covariance structure of measured data. The existence of a single parameter $\tau$ characterizing the Wishart spectrum can potentially be used as a single process-quality indicator.

The basic idea that the information content of many system parameters is collectively present in $\tau$  makes it  a potential system-level diagnostic variable and can be useful for  fault detection. For example, consider a real world scenario in which the eigenvalue spectrum of a covariance/correlation matrix changes when a machine starts developing a fault. As this would 
$\tau$ deviating it from $\tau_{\rm fault free} $, a comparison of the two could serve as an early-warning signal, rather than monitoring thousands of eigenvalues. 
For Wishart matrices this is particularly useful because Wishart spectra appear in diverse areas e.g. reduced density matrices, covariance matrices, random quantum states, entanglement spectra, and statistical descriptions of noisy quantum systems. 

The present numerical analysis is confined to one-point spectral correlations only and does not analyze the higher order local spectral correlations and the role complexity parameter plays in their evolution as system parameters change. A complete information about the spectral statistics renders such analysis highly desirable. With eigenfunctions describing the relevant directions of the dynamics as system parameters change, a complexity parameter formulation of the eigenfunctions is also relevant for principal component analysis.

\acknowledgments

Pragya Shukla is grateful to Anusandhan National Research Foundation(ANRF), India for
 the financial support provided for the research under Matrics grant
scheme (FILE NO. ANRF/ARGM/2025/000587/TS).

\end{document}